\documentclass[aps,prl,twocolumn,10pt,footinbib]{revtex4-2}

\usepackage{amsmath,amsfonts,amsthm,amssymb}
\usepackage{array}
\usepackage{physics}
\usepackage{microtype}
\usepackage{tikz}
\usetikzlibrary{quantikz2,arrows.meta,calc,positioning}
\usepackage{hyperref}
\usepackage{tcolorbox}

\definecolor{protocolblue}{HTML}{100CB5}  
\definecolor{protocolbg}{HTML}{F2F2FF}   
\newtcolorbox[auto counter]{protocolbox}[2][]{%
	colframe=protocolblue,
	colbacktitle=protocolblue,
	colback=protocolbg,
	coltitle=white,
	fonttitle=\small\bfseries,
	fontupper=\small,
	title={Box~\thetcbcounter. #2},
	boxrule=0.7pt,
	arc=2pt,
	boxsep=0pt,
	left=8pt, right=8pt,
	top=5pt, bottom=5pt,
	toptitle=3pt, bottomtitle=3pt,
	before skip=8pt, after skip=8pt,
	#1
}
\definecolor{citationgreen}{RGB}{0,120,0}
\hypersetup{colorlinks=true, linkcolor=black, citecolor=citationgreen, urlcolor=black,
  pdftitle={Tight error tolerance thresholds for quantum key distribution}, pdfauthor={}}
\NewCommandCopy{\originaleqref}{\eqref}
\RenewDocumentCommand{\eqref}{m}{%
  \begingroup\hypersetup{linkcolor=red}\color{red}\originaleqref{#1}\endgroup}
\allowdisplaybreaks[1]

\newtheoremstyle{paperplain}{\topsep}{\topsep}{\itshape}{}{\normalfont\mdseries}{.}{.5em}{}
\theoremstyle{paperplain}
\newtheorem{theorem}{Theorem}
\newtheorem{lemma}{Lemma}
\newtheorem{corollary}{Corollary}

\begin{document}

\title{Tight error tolerance thresholds for quantum key distribution}
\author{Zhenghang Shi}
\affiliation{Center for Quantum Information, Institute for Interdisciplinary Information Sciences, Tsinghua University, Beijing 100084, China}
\author{Xiao Ling}
\affiliation{Center for Quantum Information, Institute for Interdisciplinary Information Sciences, Tsinghua University, Beijing 100084, China}
\author{Quan Gu}
\affiliation{Center for Quantum Information, Institute for Interdisciplinary Information Sciences, Tsinghua University, Beijing 100084, China}
\author{Zhenyu Du}
\affiliation{Center for Quantum Information, Institute for Interdisciplinary Information Sciences, Tsinghua University, Beijing 100084, China}
\author{Xiongfeng Ma}
\email{xma@tsinghua.edu.cn}
\affiliation{Center for Quantum Information, Institute for Interdisciplinary Information Sciences, Tsinghua University, Beijing 100084, China}

\begin{abstract}
The security of quantum key distribution rests on the principle that information gain entails disturbance. How much disturbance can Alice and Bob tolerate and still extract a secret key? For equal error rates in the tested bases, we prove that the BB84 threshold under general classical postprocessing of the prescribed $X/Z$ measurement outcomes is exactly $1/5$, resolving a question open for more than two decades. 
The same proof gives the six-state threshold of $(5-\sqrt5)/10 \approx 27.64\%$. 
Below each threshold, advantage distillation generates secret key against arbitrary attacks. 
At and above it, a compatible Pauli attack rules out a positive net key rate. 
Quantum operations at one end leave both thresholds unchanged. 
Remarkably, local operations on just two qubits per party, implemented as bilateral parity checks, already suffice to distill a secret key from any entangled two-qubit state, attaining the ultimate error tolerance of unrestricted local operations and classical communication.
\end{abstract}

\maketitle
\pagestyle{plain}
\setcounter{secnumdepth}{1} % Number the main sections in the discussion draft.
\section{introduction}
Quantum key distribution (QKD)~\cite{BB84,E91} allows two remote parties, Alice and Bob, to establish a secret key using quantum signals and authenticated public communication. In BB84, information gained by an eavesdropper, Eve, about bits encoded in one basis disturbs the correlations tested in the conjugate basis~\cite{Miyadera2006}. Alice and Bob estimate the quantum bit error rate (QBER) by comparing a random sample of their outcomes in each basis~\cite{LoChau1999}. Channel noise and eavesdropping can give the same error rates. A security guarantee must cover every attack consistent with those rates~\cite{ShorPreskill2000}. Once Alice and Bob have measured, they face a classical key-agreement problem~\cite{Maurer1993}. They use public discussion to distill a key from their measurement records, while Eve may retain quantum side information. How much error can they tolerate and still generate secret key at a positive rate?

To establish a lower bound on error tolerance, it suffices to give one protocol, within the allowed class of operations, that achieves a positive secret-key rate against every attack consistent with the observed error rates, including attacks correlated across signals. With two-way classical communication, Gottesman and Lo~\cite{GottesmanLo2003} obtained lower bounds of $18.9\%$ for BB84 and $26.4\%$ for the six-state protocol~\cite{Bruss1998}. Chau raised these bounds to $1/5$ and approximately $27.64\%$, respectively~\cite{Chau2002}. Other linear codes can improve the key rate at a given QBER~\cite{Du2025}, while numerical studies of code-based postselection and a converse for adaptive linear processing point to Chau's six-state bound as the threshold~\cite{Khatri2017,Tsurumaru2026}. 
With unrestricted local operations and classical communication (LOCC), the entanglement purification protocol of Bennett, DiVincenzo, Smolin, and Wootters gives positive rates below $25\%$ for BB84 and $1/3$ for six-state QKD~\cite{BDSW1996}. 
For the same BB84 test statistics, Sun \textit{et al.}\ showed that $25\%$ can already be reached by measuring the key pairs in the $Y$ basis~\cite{Sun2025}.

To establish an upper bound, it suffices to exhibit a single attack compatible with the observed error rates that rules out a positive net key rate for every allowed postprocessing scheme. For the classical threshold, Alice and Bob perform the prescribed measurements and may apply arbitrary classical postprocessing to their records. 
They have access to unlimited two-way authenticated public communication, private and public randomness, and preshared randomness of arbitrary distribution independent of the signals and Eve. 
Eve sees the full public transcript. The public classical channel is their only means of communication after signal transmission, and they have no preshared entanglement. 
The net rate deducts the cost of the preshared randomness from the length of the uniform secret key they produce. 
A standard upper bound comes from an intercept--resend attack, in which Eve measures each signal in a randomly chosen protocol basis and resends the resulting state. A wrong basis choice randomizes Bob's sifted bit, yielding a QBER of $25\%$ for BB84 and $1/3$ for six-state QKD.
%Given Eve's record, Alice's and Bob's sifted bits are independent. 
More generally, key distillation is possible only if the observed data certify entanglement~\cite{Curty2004}.

For more than two decades, it remained open whether classical postprocessing could improve on Chau's lower bounds. In BB84, for example, the observed data still certify entanglement for equal QBER $1/5 \le e < 1/4$ in both bases. Can Alice and Bob extract a key in this interval by first measuring in the prescribed $X/Z$ bases and then applying arbitrary classical processing to their outcomes?

% We prove that the exact thresholds for classical postprocessing of the prescribed measurement outcomes are $1/5$ for BB84 and $(5-\sqrt5)/10$ for six-state QKD when the tested bases give equal error rates. For each protocol, we construct a compatible attack at and above the threshold. After any round of public discussion, Bob's entropy advantage over Eve about any candidate key is at most the entropy of the preshared randomness conditional on the public record. We rule out positive net key growth for any distribution of this randomness. The two upper bounds meet Chau's lower bounds~\cite{Chau2002}.
Here we show that the answer is no. For equal error rates in the tested bases, we prove that the exact thresholds under general classical postprocessing of the prescribed measurement outcomes are $1/5$ for BB84 and $(5-\sqrt{5})/10$ for six-state QKD. For each protocol, we construct a compatible attack at and above the threshold. After any round of public discussion, Bob's entropy advantage over Eve regarding any candidate key is at most the entropy of the preshared randomness conditioned on the public transcript, and we rule out positive net key growth for any distribution of this randomness. 
The resulting upper bounds match Chau's lower bounds~\cite{Chau2002}.

We further examine whether local quantum operations can improve error tolerance. 
Once either party performs the prescribed key measurement, even unrestricted quantum operations at the other end leave both thresholds unchanged. 
Remarkably, minimal quantum processing on both sides---local operations on two qubits per party---already suffices to distill a secret key from any entangled two-qubit state. 
Specifically, we construct a sequence of bilateral parity checks in which Alice and Bob each apply a local CNOT from a retained qubit to a fresh qubit and measure the target. 
They then measure the surviving pairs in the complementary basis and extract a key by classical advantage distillation. 
This protocol achieves a positive key rate for any entangled Bell-diagonal state, attaining the full positive-rate region of unrestricted LOCC~\cite{BDSW1996}.
Combined with single-copy local filtering and bilateral Pauli randomization~\cite{Horodecki1997}, it extends to independent copies of any known entangled state, establishing two-qubit entanglement as both a necessary and sufficient condition for secret-key distillation under local two-qubit operations.

\section{Fixed-measurement key distillation and the BB84 threshold}
\label{sec:fixed-readout}

We first determine when general classical postprocessing of fixed-basis measurement outcomes yields a positive key rate and apply the result to BB84. In a classical-classical (CC) protocol, both parties perform the prescribed measurements before any classical postprocessing. Each party may then compute a public message, decide whether to stop or abort, or output a key based on its measurement record, private randomness, the preshared randomness, and the public transcript so far. This transcript includes all public randomness and public decisions. Box~\ref{box:bb84} gives the prepare-and-measure BB84 protocol.

\begin{protocolbox}[label={box:bb84}]
	{BB84 protocol~\cite{BB84}, a prepare-and-measure protocol}
	\begin{list}{}{%
			\setlength{\leftmargin}{2em}%
			\setlength{\labelwidth}{1.5em}%
			\setlength{\labelsep}{0.5em}%
			\setlength{\topsep}{0pt}%
			\setlength{\partopsep}{0pt}%
			\setlength{\itemsep}{3pt}%
			\setlength{\parsep}{0pt}%
		}
		\item[(1)] \textit{State preparation.} Alice independently chooses a uniform bit and a uniform basis. She encodes bits $0$ and $1$ as $\ket{0}$ and $\ket{1}$ in the $Z$ basis, or as $\ket{+}$ and $\ket{-}$ in the $X$ basis, respectively, where $\ket{\pm}=(\ket{0}\pm\ket{1})/\sqrt{2}$.
		
		\item[(2)] \textit{Transmission and measurement.} Alice sends the qubit to Bob, who independently chooses the $Z$ or $X$ basis and measures it.
		
		\item[(3)] \textit{Sifting and testing.} Alice and Bob announce their bases and retain the matched rounds. In each matched basis, they publicly compare a random sample of their bits to estimate the error rate.
		
		\item[(4)] \textit{Key distillation.} They process the remaining sifted bits using authenticated public communication to obtain a shared secret key, or abort.
	\end{list}
	
\end{protocolbox}

The preparation step in Box~\ref{box:bb84} has an equivalent entanglement-based description, in which Alice prepares a Bell pair, measures one qubit in her chosen basis, and sends the other to Bob. Conditioned on her outcome, the transmitted qubit is in the corresponding BB84 signal state~\cite{ShorPreskill2000}.

In this entanglement-based picture, consider independent copies of a two-qubit state $\varrho_{AB}$ with a prescribed key basis, denoted by $Z$. Let $\ket{\Phi_{00}}=(\ket{00}+\ket{11})/\sqrt{2}$ and define
\begin{equation}
  \ket{\Phi_{uv}}=(I\otimes X^u Z^v)\ket{\Phi_{00}},
  \qquad u,v\in\{0,1\}.
  \label{eq:bell-basis}
\end{equation}
The labels $u,v$ specify bit and phase errors relative to the target pair. We first fix their joint distribution $q_{uv}=\expval{\varrho_{AB}}{\Phi_{uv}}$, written in Pauli order as
\begin{equation}
  \vec q=(q_0,q_x,q_y,q_z)=(q_{00},q_{10},q_{11},q_{01}).
  \label{eq:bell-probabilities}
\end{equation}
Since same-basis error observables are diagonal in the Bell basis, testing all three Pauli bases determines $\vec q$. By contrast, BB84 tests only $Z$ and $X$, generally fixing just the bit- and phase-error marginals,
\begin{equation}
  e_b=q_x+q_y,\qquad e_p=q_z+q_y .
  \label{eq:bb84-errors}
\end{equation}
For a specified $\vec q$, let $\mathcal F(\vec q)$ denote the family of two-qubit states with these Bell probabilities. From $\vec q$ alone, Alice and Bob cannot distinguish states within $\mathcal F(\vec q)$ and must choose a protocol sequence $\{\Pi_n\}$ based solely on $\vec q$.

When both parties perform the prescribed $Z$ measurement, the net key rate guaranteed by $\vec q$---measured in secret bits per raw input pair, including pairs used for testing or discarded---is
\begin{equation}
 R_{\mathrm{CC}}^{Z}(\vec q)
 =\sup_{\{\Pi_n\}_{n\ge1}}\liminf_{n\to\infty}\frac{\ell_n-m_n}{n}.
 \label{eq:onesided-rates}
\end{equation}
Here $\Pi_n$ is a CC protocol on $n$ pairs, $\ell_n$ is the key length on acceptance, and $m_n=H(W)$ is the entropy of the preshared randomness, independent of the input, Eve, and the private and public randomness. On every $\varrho_{AB}\in\mathcal F(\vec q)$, with Eve holding a purification of $\varrho_{AB}^{\otimes n}$, a valid sequence must accept with probability $p_{\rm acc}^{(n)}\to1$ and have vanishing correctness and secrecy errors $\epsilon_c^{(n)},\epsilon_s^{(n)}$ on acceptance. On each such source we also require
\begin{equation}
  m_n\bigl(1-p_{\rm acc}^{(n)}+\epsilon_c^{(n)}+\epsilon_s^{(n)}\bigr)=o(n).
  \label{eq:seed-rate-condition}
\end{equation}
This condition rules out pathological cases in which preshared randomness alone yields a positive net key rate~\footnote{In the example in Sec.~\ref{sec:s-seed-counterexample} of the Supplemental Material~\cite{SupplementalMaterial}, Alice and Bob ignore the quantum source and simply output their preshared string. Its secrecy error vanishes even though its length exceeds its entropy by $n+O(1)$ bits.}.

% The family includes the Bell-diagonal state
% \begin{equation}
%   \rho_{\mathrm{Bell}}(\vec q)
%   =\sum_{u,v}q_{uv}\ketbra{\Phi_{uv}} .
%   \label{eq:bell-representative}
% \end{equation}
% Eve can realize Eq.~\eqref{eq:bell-representative} by applying the same Pauli channel independently to each transmitted qubit and retaining its purifying environment. Any rate guaranteed over $\mathcal F(\vec q)$ must be achievable on this source. Conversely, in a virtual twirl, Alice and Bob choose a Pauli uniformly and independently for each pair and apply it to both qubits before measurement~\cite{Watanabe2007}. Each choice is public. The Pauli either flips both $Z$ outcomes or leaves both unchanged, so relabelling the measured bits reproduces the virtual outcomes and Eve's conditional state for each choice. Averaging over the choices gives the Bell-diagonal marginal in Eq.~\eqref{eq:bell-representative}. Eve's original systems and the public Pauli choices together form an extension of that marginal, obtainable by a channel on its purification. Thus a CC protocol secure on that purification is secure over the whole family when run on the relabelled strings.

The family $\mathcal F(\vec q)$ includes the Bell-diagonal state
\begin{equation}
  \rho_{\mathrm{Bell}}(\vec q)
  =\sum_{u,v}q_{uv}\ketbra{\Phi_{uv}} .
  \label{eq:bell-representative}
\end{equation}
Eve can realize $\rho_{\mathrm{Bell}}(\vec q)$ by applying the same Pauli channel independently to each transmitted qubit and retaining its purifying environment, so any rate guaranteed over $\mathcal F(\vec q)$ must be achievable on this source. Conversely, consider a virtual bilateral twirl in which Alice and Bob independently draw a uniform Pauli for each pair, announce it publicly, and apply it to both qubits before measurement~\cite{Watanabe2007}. Each bilateral Pauli either flips both $Z$ outcomes or leaves them unchanged, so simply relabeling the measured bits reproduces the virtual outcomes and Eve's conditional state for every choice. Averaging over the public Pauli choices yields the Bell-diagonal marginal $\rho_{\mathrm{Bell}}(\vec q)$. Because Eve's original systems together with the public choices form an extension of this marginal, they can be obtained by a channel acting on a purification of $\rho_{\mathrm{Bell}}(\vec q)$. Consequently, any CC protocol secure on that purification remains secure over all of $\mathcal F(\vec q)$ when applied to the relabeled strings.

\begin{theorem}[General fixed-readout criterion]
\label{thm:classical}
With bit labels chosen so that $q_x+q_y\le 1/2$, the net rate defined in Eq.~\eqref{eq:onesided-rates} satisfies
\begin{equation}
  R_{\mathrm{CC}}^Z(\vec q)>0
  \quad\Longleftrightarrow\quad
  (q_0-q_z)^2>(q_x+q_y)(q_0+q_z) .
  \label{eq:classicalcriterion}
\end{equation}
\end{theorem}

\begin{proof}[Proof sketch]
When the strict inequality in Eq.~\eqref{eq:classicalcriterion} holds, repetition-code advantage distillation followed by one-way key extraction gives a positive rate~\cite{Chau2002}. The check bits can be announced publicly~\cite[Sec.~4.2, Lemma~4]{Du2025}.

For the converse, suppose the inequality fails and Eve applies the corresponding Pauli attack independently to each signal. Let $U_j$ be any candidate key Alice computes after round $j$ of public discussion. For almost every transcript $t$ through that round, Bob's entropy advantage over Eve is at most the remaining uncertainty about the preshared randomness $W$,
\begin{equation}
 H(U_j\mid E^n,t)-H(U_j\mid V_B,W,t)\le H(W\mid t),
 \label{eq:transcript-advantage}
\end{equation}
where $E^n$ is Eve's quantum system and $V_B$ comprises Bob's raw bits and private randomness.

Fix $W=w$. An auxiliary observer sees Alice's raw string through a channel that erases every disagreement and an equal probability mass of agreements. Eve can read the agreement flag without disturbing her state. On agreements, failure of the strict inequality means that the erasure probability is at least the squared overlap of Eve's two conditional states. Lemma~\ref{lem:s-erasure-comparison} of the Supplemental Material~\cite{SupplementalMaterial}, applied one signal at a time with the other outputs as side information, thus bounds Eve's uncertainty by the observer's. Given the erasure record, both bits are known on visible positions and are independent and uniform on erased positions. Each public message restricts only its sender's data, so this conditional independence persists after every round. The observer's uncertainty is therefore at most Bob's. Averaging over $w$ given $t$ and applying the entropy chain rule gives Eq.~\eqref{eq:transcript-advantage}.

For the final key, average Eq.~\eqref{eq:transcript-advantage} over accepted transcripts. The remaining seed entropy on acceptance is at most $m_n/p_{\rm acc}^{(n)}$. Secrecy bounds Eve's uncertainty from below and correctness bounds Bob's from above~\cite{CoverThomas2006,Winter2016}, giving $p_{\rm acc}^{(n)}(1-\epsilon_c^{(n)}-\epsilon_s^{(n)})\ell_n\le m_n+o(1)$. Under the sufficient condition in Eq.~\eqref{eq:seed-rate-condition}, this yields $\ell_n\le m_n+o(n)$ and hence zero net rate.
\end{proof}

We now apply Theorem~\ref{thm:classical} to the original BB84 protocol. With $Z$ as the reference key basis, the matched $Z$ and $X$ samples estimate the error rates $e_b$ and $e_p$ in Eq.~\eqref{eq:bb84-errors}, respectively. For $e_b=e_p=e$ and $0\le e\le1/2$, the compatible Bell probabilities are
\begin{equation}
  \vec q=(1-2e+q_y,e-q_y,q_y,e-q_y),\qquad 0\le q_y\le e .
  \label{eq:bb84family}
\end{equation}

Let $K_{\mathrm{CC}}^{\mathrm{BB84}}(e)$ denote the net key rate that Alice and Bob can guarantee from these two test results by processing their sifted bits. Security is required against general attacks, including attacks correlated across signals. The same protocol sequence must deliver the claimed rate with probability tending to one on every input sequence for which both sample error rates converge in probability to $e$.

\begin{theorem}[BB84 error tolerance]
\label{thm:bb84}
For $e_b=e_p=e$ with $0\le e\le1/2$, the net key rate guaranteed under general classical postprocessing of the sifted bits satisfies
\begin{equation}
  K_{\mathrm{CC}}^{\mathrm{BB84}}(e)>0
  \quad\Longleftrightarrow\quad e<1/5 .
  \label{eq:bb84-threshold}
\end{equation}
\end{theorem}

\begin{proof}
For $e<1/5$, we use Chau's achievability condition for advantage distillation~\cite{Chau2002}. In the $Z$ readout, the parameters of Eq.~\eqref{eq:bell-abcd} satisfy $a=1-e$, $b=e$, and $c\ge1-3e>0$ for all compatible $q_y$. In particular,
\begin{equation*}
 c^2-ab\ge(1-5e)(1-2e)>0 .
\end{equation*}
With an even block length $L$, Eq.~\eqref{eq:virtual-basis-errors} gives a logical bit-error rate independent of $q_y$ and a phase bias at least $(1-3e)^L/(a^L+b^L)$. The strict gap gives one fixed $L$ and one positive CSS rate from these two bounds, uniformly over $q_y$~\cite{ShorPreskill2000}. The rate remains positive throughout a sufficiently small confidence region from the original $X/Z$ tests. In the virtual protocol, bilateral Pauli twirling and random grouping control the error frequencies of the B checks on the untested $Z$-basis sifted rounds, as in Appendix~\ref{sec:em-general}. The bounds for CSS extraction come from the original tests, so no tests on the surviving blocks are needed. The B checks and CSS extraction are implemented by classical processing of the measured bits~\cite[Theorem~6]{GottesmanLo2003}. This gives $K_{\mathrm{CC}}^{\mathrm{BB84}}(e)>0$ against general attacks.

For $1/5\le e\le1/2$, let Eve independently apply the Pauli channel with probabilities
\begin{equation}
 (q_0,q_x,q_y,q_z)=(1-2e,e,0,e)
 \label{eq:bb84-attack}
\end{equation}
and retain its purification. Both test error rates equal $e$, and
\begin{equation}
  \begin{split}
  &(q_0-q_z)^2-(q_x+q_y)(q_0+q_z)\\
  &\quad=(1-3e)^2-e(1-e)=(1-5e)(1-2e)\le 0 .
  \end{split}
	\label{eq:bb84delta0}
\end{equation}
Because the attack is independent across signals and $X/Z$ symmetric ($q_x=q_z$), every remaining sifted $X$ round is equivalent to a $Z$ round up to a local unitary on Eve's system. Theorem~\ref{thm:classical} therefore rules out a positive net rate even under joint postprocessing of both sifted bases.
% Since $q_x=q_z$, interchanging $X$ and $Z$ leaves the channel invariant. Conditional on the bases, the random test positions, and the revealed test data, the remaining sifted inputs are in a product state. An isometry on Eve's register identifies each sifted $X$ round with a $Z$ round. The converse in Theorem~\ref{thm:classical} therefore rules out a positive net rate even for joint processing of both sifted bases on this compatible attack.

\end{proof}

\section{Quantum processing at one end}
\label{sec:one-sided}
Can Alice and Bob tolerate higher error rates if one or both parties perform local quantum operations before measuring? Figure~\ref{fig:protocol-setting} illustrates the four settings. A party with quantum access may retain its qubits, act jointly on them and local ancillas, and adapt subsequent operations to local outcomes and the public transcript. The communication and preshared resources remain the same as in CC. We first consider classical-quantum (CQ) and quantum-classical (QC) protocols, in which one party performs the prescribed key measurement.

\begin{figure}[tb]
\centering
% The left and right columns refer to Alice and Bob in both protocols.
\begin{tikzpicture}[
  x=1pt,y=1pt,font=\normalfont\normalsize,
  every node/.style={inner xsep=2pt,inner ysep=1pt},
  line width=.45pt,>=stealth
]
  \node at (0,83) {\textit{Entanglement distribution}};
  \node (source) at (0,62) {Pair source};
  \node (alice) at (-70,62) {Alice};
  \node (bob) at (70,62) {Bob};
  \draw[->] (source.west) -- node[above] {$A^n$} (alice.east);
  \draw[->] (source.east) -- node[above] {$B^n$} (bob.west);

  \draw (-119,53) -- (119,53);
  \foreach \y/\setting/\aliceaction/\bobaction in {
    43/CC/Measure in $Z$/Measure in $Z$,
    29/CQ/Measure in $Z$/Quantum operations,
    15/QC/Quantum operations/Measure in $Z$,
     1/QQ/Quantum operations/Quantum operations}{
    \node at (-70,\y) {\aliceaction};
    \node at (  0,\y) {$\mathrm{\setting}$};
    \node at ( 70,\y) {\bobaction};
  }

  \draw (-119,-9) -- (119,-9);
  \node at (0,-22) {\textit{Prepare-and-measure BB84}};
  \node (sender) at (-70,-43) {Alice prepares};
  \node (receiver) at (70,-43) {Bob receives};
  \draw[->] (sender.east) -- node[above] {quantum signal} (receiver.west);
  \node at (-70,-58) {Classical record};
  \node at (0,-58) {$\mathrm{CQ}$};
  \node at (70,-58) {Incoming qubit};
\end{tikzpicture}
\caption{Local operations available to Alice (first letter) and Bob (second letter). C denotes classical processing of the prescribed measurement record and Q permits joint quantum operations on the party's own qubits. For distributed pairs, exchanging Alice and Bob interchanges CQ and QC. In prepare-and-measure BB84, Alice prepares a quantum signal and keeps a classical record of its bit and basis~\cite{BB84,ShorPreskill2000}. Only Bob receives a quantum input (CQ). His prescribed measurement gives CC. In the entanglement-based description Eve holds the purification of the shared state. All public messages are available to her.}
\label{fig:protocol-setting}
\end{figure}

We define $R_{\mathrm{CQ}}^{Z}(\vec q)$ and $R_{\mathrm{QC}}^{Z}(\vec q)$ via Eq.~\eqref{eq:onesided-rates} by taking the supremum over CQ and QC protocols, respectively, for the same family $\mathcal F(\vec q)$. Because the party with quantum access can immediately perform the prescribed $Z$ measurement, every rate achievable by CC is also achievable by CQ and QC.

For the converse, any CQ protocol secure over $\mathcal F(\vec q)$ must in particular be secure on the Bell-diagonal state $\rho_{\mathrm{Bell}}(\vec q)$. Labeling Eve's orthonormal purification states by the bit and phase errors $u,v$ of Eq.~\eqref{eq:bell-basis}, Alice's $Z$ outcome $x$ leaves Bob and Eve in
\begin{equation}
 \ket{\psi_x}_{BE}
 =\sum_{u,v=0}^{1}(-1)^{xv}\sqrt{q_{uv}}\,
    \ket{x\oplus u}_B\ket{u,v}_E .
 \label{eq:one-sided-flag}
\end{equation}
For each fixed $x$, Bob's $Z$-basis state $\ket{x\oplus u}_B$ is perfectly correlated with Eve's bit-error label $u$. Dephasing Bob's qubit in $Z$ therefore produces the exact same joint state as dephasing Eve's label $u$. Because dephasing Eve's register commutes with Alice's and Bob's operations, applying it after the protocol preserves their output statistics and cannot increase Eve's information about the key. Consequently, the CQ protocol remains secure on the $Z$-dephased input with the same key length and acceptance probability.

Operationally, dephasing Bob's $n$ qubits in $Z$ is equivalent to measuring them in $Z$ to obtain a classical string $y^n$ and preparing the basis state $\ket{y^n}$. A classical Bob in a CC protocol on the original Bell-diagonal source can therefore perform the $Z$ measurement, record $y^n$, and classically simulate his entire quantum protocol starting from $\ket{y^n}$. 
This simulation reproduces the exact joint state of the outputs, the public transcript, and Eve's system in the $Z$-dephased CQ protocol, including the acceptance decision. Thus CC on $\rho_{\mathrm{Bell}}(\vec q)$ achieves every rate guaranteed by CQ over $\mathcal F(\vec q)$, and the public twirl in Sec.~\ref{sec:fixed-readout} transfers that rate to the full family. Exchanging Alice and Bob leaves every Bell projector invariant and yields the same upper bound for QC, giving
\begin{equation}
 R_{\mathrm{CQ}}^Z(\vec q)=R_{\mathrm{QC}}^Z(\vec q)=R_{\mathrm{CC}}^Z(\vec q).
 \label{eq:onesidedequality}
\end{equation}

\begin{corollary}[One-sided error tolerance]
\label{cor:onesided}
With the bit labels of Theorem~\ref{thm:classical}, CQ and QC each guarantee a positive key rate exactly when
\begin{equation}
 (q_0-q_z)^2>(q_x+q_y)(q_0+q_z).
\end{equation}
For BB84 with equal error rates in the two tested bases, the error tolerance is $1/5$ in both settings.
\end{corollary}

The first claim follows from Eq.~\eqref{eq:onesidedequality} and Theorem~\ref{thm:classical}. For the BB84 upper bound, we may grant Bob advance access to Alice's eventually public basis string.
Starting from the fixed-$Z$ source, the parties sample an independent BB84 basis string, and Bob applies a Hadamard on each $X$ round. Since the Pauli attack in Eq.~\eqref{eq:bb84-attack} acts independently on each signal and is $X/Z$ symmetric, this reproduces the BB84 input up to a unitary on Eve's system. The parties can therefore run the original protocol on the simulated input and obtain secret key at the same net rate, even if Bob acts jointly on all qubits before sifting. The fixed-$Z$ converse rules out a positive net rate for $1/5\le e\le1/2$ in CQ and, by symmetry, in QC. For $e<1/5$, Theorem~\ref{thm:bb84} gives the matching lower bound against general attacks.

\section{Local two-qubit operations at both ends}
\label{sec:bilateral}
We have shown that without quantum processing at both ends, error tolerance remains strictly below the entanglement limit. In the quantum-quantum (QQ) setting, Alice and Bob have access to unrestricted LOCC. The entanglement purification protocol of Bennett \textit{et al.}\ then achieves a positive key rate for every entangled Bell-diagonal state ($\max_\mu q_\mu>1/2$)~\cite{BDSW1996}. In BB84 with equal test error rates, Eq.~\eqref{eq:bb84family} guarantees $q_0\ge 1-2e>1/2$ whenever $e<1/4$, whereas at $e=1/4$ an intercept--resend attack distributes a separable state, precluding key distillation altogether~\cite{Curty2004}. Unrestricted LOCC thus closes the gap completely. However, such purification protocols rely on complex collective operations across many qubits. Can minimal quantum processing---local operations on just two qubits per party---already reach this ultimate limit?

% In quantum-quantum (QQ) protocols, Alice and Bob can perform arbitrary local quantum operations and exchange classical messages. This is the usual LOCC setting. For BB84 with equal test error rates $e<1/4$, the Bell fidelity satisfies $q_0\ge 1-2e>1/2$ by Eq.~\eqref{eq:bb84family}. The entanglement purification protocol of Bennett \textit{et al.}\ therefore gives a positive key rate~\cite{BDSW1996}. At $e=1/4$, Eve can measure each signal in a uniformly chosen BB84 basis and resend the state she finds. This intercept--resend attack gives $25\%$ errors in each tested basis and distributes a separable state, precluding key even under LOCC~\cite{Curty2004}. Can local two-qubit operations reach this limit?

% Consider a sequence of local parity checks. At each check Alice and Bob each couple one retained qubit to one fresh qubit, measure the fresh qubit, and use the public outcomes to decide whether to keep the retained pair. Let $R_2(\vec q)$ denote the optimal rate using such checks, single-qubit operations, and classical processing on independent copies of $\rho_{\mathrm{Bell}}(\vec q)$. Let $R_{\mathrm{LOCC}}(\vec q)$ denote the optimal rate under unrestricted LOCC. Both are net key rates per raw input pair, with the resource accounting in Eq.~\eqref{eq:onesided-rates}.

The answer is yes: a sequence of bilateral parity checks suffices. In each step, Alice and Bob locally couple a retained qubit to a fresh qubit, measure the fresh qubit, and publicly compare their outcomes to decide whether to keep the retained pair. Following the resource accounting of Eq.~\eqref{eq:onesided-rates}, let $R_2(\vec q)$ denote the optimal net key rate per raw input pair on independent copies of $\rho_{\mathrm{Bell}}(\vec q)$ using such checks, single-qubit operations, and classical processing, and let $R_{\mathrm{LOCC}}(\vec q)$ denote the optimal rate under unrestricted LOCC.

\begin{theorem}[Local two-qubit operations]
\label{thm:quantum}
Bilateral parity checks using local two-qubit operations attain the full positive-rate region of unrestricted LOCC on independent copies of $\rho_{\mathrm{Bell}}(\vec q)$,
\begin{equation}
 \begin{split}
 R_2(\vec q)>0
 &\quad\Longleftrightarrow\quad \max_\mu q_\mu>\tfrac12\\
 &\quad\Longleftrightarrow\quad R_{\mathrm{LOCC}}(\vec q)>0 .
 \end{split}
 \label{eq:quantumcriterion}
\end{equation}
\end{theorem}

In the achieving protocol (Fig.~\ref{fig:bstep}), each party uses the retained qubit as a control across a sequence of checks and, upon success, measures it in $X$ for classical advantage distillation. Appendix~\ref{sec:em-independent} shows that a finite number of checks suffices for every entangled Bell-diagonal input. Because each target is measured before the next check, independent pairs arriving in sequence require only two qubits at a time per party: the retained control and the incoming target. Moreover, this result extends to independent copies of any known entangled two-qubit state. 
Single-copy local filtering can produce a state of Bell fidelity greater than $1/2$ with nonzero probability~\cite{Horodecki1997}, and public bilateral Pauli randomization preserves this fidelity while reducing the surviving pairs to the Bell-diagonal input of Theorem~\ref{thm:quantum}, as in Sec.~\ref{sec:fixed-readout}.
The filter's success probability simply scales the net key rate by a positive factor.

\begin{table*}[!htbp]
	\centering
	\caption{Conditions for a positive net key rate. Column two refers to independent copies of a Bell-diagonal state $\rho_{\mathrm{Bell}}(\vec q)$, with $q_x+q_y\le 1/2$ for the prescribed readout. Columns three and four give thresholds against general attacks for equal error rates $0\le e\le 1/2$ in the tested bases, corresponding to BB84 and six-state QKD in the CC, CQ, and QC settings. CC uses the prescribed key readout on both sides, and CQ or QC on one side. The QQ rows start from shared qubit pairs and allow two-sided quantum processing before key readout.}
	\label{tab:thresholds}
	\begin{ruledtabular}
		\begin{tabular}{lccc}
			Local processing & Bell-basis probabilities & $X,Z$ tests (BB84) & $X,Y,Z$ tests (six-state)\\
			\hline
			CC & $(q_0-q_z)^2>(q_x+q_y)(q_0+q_z)$ & $e<1/5$ & $e<(5-\sqrt5)/10$\\
			CQ or QC & $(q_0-q_z)^2>(q_x+q_y)(q_0+q_z)$ & $e<1/5$ & $e<(5-\sqrt5)/10$\\
			QQ, two-qubit checks & $\max_\mu q_\mu>1/2$ & $e<1/4$ & $e<1/3$\\
			QQ, unrestricted LOCC & $\max_\mu q_\mu>1/2$ & $e<1/4$ & $e<1/3$\\
		\end{tabular}
	\end{ruledtabular}
\end{table*}
Consider now an entanglement-based setting in which Alice and Bob estimate only the $X$ and $Z$ error rates, as in BB84. Because these two rates leave $q_y$ undetermined, the parties must choose the number of checks without knowing $q_y$. When both rates equal $e<1/4$, Eq.~\eqref{eq:bb84family} gives
\begin{equation}
 \begin{split}
 q_0 &=1-2e+q_y\ge 1-2e>\tfrac12,\\
 q_0-q_z &=1-3e+2q_y\ge 1-3e>e .
 \end{split}
 \label{eq:bb84-qq}
\end{equation}
The gap $q_0-q_z-e\ge 1-4e>0$ lets the parties fix a single number of checks that works for every $q_y$ compatible with $e$. Appendix~\ref{sec:em-general} extends this construction to general attacks via random grouping and tests on the surviving pairs, using the same local two-qubit checks. Because the attack in Eq.~\eqref{eq:bb84-attack} distributes a separable state at and above $25\%$, local two-qubit parity checks attain the full $25\%$ LOCC threshold for symmetric $X/Z$ test statistics~\cite{BDSW1996,Horodecki1997,Pirandola2026}.

Table~\ref{tab:thresholds} compares the thresholds across all classes of local processing when Alice and Bob monitor two-basis ($X,Z$) or three-basis ($X,Y,Z$) error rates, as in BB84 and six-state QKD. Adding the $Y$-basis test fixes the remaining Bell-basis probability. For equal error rates in all three bases, Theorem~\ref{thm:classical} and Corollary~\ref{cor:onesided} give the threshold $(5-\sqrt5)/10\simeq 27.64\%$ for CC, CQ, and QC, whereas bilateral two-qubit checks again reach the LOCC threshold of $1/3$ (Appendix~\ref{sec:em-six-state}).

Although repetition-code advantage distillation attains the optimal error tolerance for classical postprocessing, other codes can yield higher key rates below threshold. For example, at $12\%$ QBER in BB84, Du \textit{et al.}\ obtained a higher rate with the $[3,2,2]$ single-parity-check code than with the repetition codes they considered~\cite{Du2025}. The same distinction applies to bilateral quantum processing, where local two-qubit checks reach the full LOCC error threshold. Determining the optimal key rate below threshold, and how to achieve it, remains open for both classical postprocessing and LOCC.

\begin{acknowledgments}
\emph{Acknowledgments.} This work was supported by the National Natural Science Foundation of China (Grant Nos.~12575023 and 12647108), the Quantum Science and Technology-National Science and Technology Major Project (Grant Nos.~2021ZD0300804 and 2021ZD0300702), and the CCF-QuantumCtek Superconducting Quantum Computing Special Cooperation Program (Grant No.~\mbox{CCF-QC2025005}).

\emph{AI use statement.} We used generative AI tools, including DeepSeek, to assist with the derivation of Theorem~\ref{thm:classical} and the revision of the manuscript. We checked the AI-assisted material and take full responsibility for the manuscript.

\emph{Note added.} While preparing this manuscript for submission, we learned of independent work by Sun, Bhatti, and Elkouss~\cite{SunBhattiElkouss2026v2} and by Mishra and Senthilkumar~\cite{MishraSenthilkumar2026} on the limits of classical key distillation. Sun, Bhatti, and Elkouss treated six-state QKD and added symmetric BB84 in their revision. Mishra and Senthilkumar extended the original six-state approach to general qubit Pauli sources. In both works, the analysis of Eve's guess of the first output bit uses conditional independence of Alice's and Bob's local data given an auxiliary variable and the public transcript. Preshared randomness can break this independence even before the first message, so these upper-bound arguments do not cover the full class of protocols with preshared randomness. We use a different proof technique based on a conditional-entropy comparison between Eve's binary-input pure-state channels and binary erasure channels. At and above the corresponding thresholds, our argument bounds Bob's entropy advantage over Eve about any candidate key after each round by the entropy of the preshared randomness conditional on the public record and rules out positive net key growth.

\end{acknowledgments}

\bibliographystyle{ref_style}
\bibliography{references}

\clearpage
\section*{End Matter}
\begingroup
\appendix
\setcounter{secnumdepth}{2}
\section{Bilateral parity checks}
\label{sec:em-checks}
\subsection{Independent pairs}
\label{sec:em-independent}
For independent copies of an entangled Bell-diagonal state, a finite block of $N$ pairs suffices to reach the positive-rate region of Theorem~\ref{thm:classical}. In each check Alice and Bob apply a local CNOT from the retained qubit to a fresh target and measure the target in $Z$ (Fig.~\ref{fig:bstep})~\cite{GottesmanLo2003,Dur1999,Dulog2026}. A disagreement rejects the block. After $N-1$ agreements they measure the retained pair in $X$ for classical advantage distillation~\cite{Sun2025}.

\begin{figure}[htb]
	\centering
	% The two local circuits run from the outer inputs toward the central outputs.
	% The gap between output columns carries only the two public measurement bits.
	\begin{quantikz}[
		column sep=6pt, row sep={26pt,between origins},
		classical gap=.75pt,
		execute at end picture={
			\coordinate (a) at (\tikzcdmatrixname-2-4);
			\coordinate (b) at (\tikzcdmatrixname-2-5);
			\node[above=7pt] at ($(\tikzcdmatrixname-1-1)!.5!(\tikzcdmatrixname-1-4)$) {Alice};
			\node[above=7pt] at ($(\tikzcdmatrixname-1-5)!.5!(\tikzcdmatrixname-1-8)$) {Bob};
			\draw[->,>=stealth] ([xshift=-7pt]\tikzcdmatrixname-1-4.west) -- (\tikzcdmatrixname-1-4.west);
			\draw[->,>=stealth] ([xshift= 7pt]\tikzcdmatrixname-1-5.east) -- (\tikzcdmatrixname-1-5.east);
			\draw[<->,double distance=.9pt,>=stealth,shorten <=6pt,shorten >=6pt]
			(\tikzcdmatrixname-2-4.east) -- node[midway,above,inner sep=1.4pt] {classical}
			node[midway,below,inner sep=1.4pt] {communication} (\tikzcdmatrixname-2-5.west);
			\node[draw,inner xsep=5pt,inner ysep=2pt] (check)
			at ($(a)!.5!(b)+(0,-30pt)$) {$p=s_A\oplus s_B$};
			\draw[->,>=stealth,double distance=.9pt] (\tikzcdmatrixname-2-4.south) |- (check.west);
			\draw[->,>=stealth,double distance=.9pt] (\tikzcdmatrixname-2-5.south) |- (check.east);
			\coordinate (fork) at ($(check.south)+(0,-19pt)$);
			\draw (check.south) -- (fork);
			\draw[->,>=stealth] (fork) -- node[above,inner sep=1pt] {$p=0$} ++(-56pt,0)
			-- ++(0,-8pt) node[below] {Keep $A'_1B'_1$};
			\draw[->,>=stealth] (fork) -- node[above,inner sep=1pt] {$p=1$} ++(56pt,0)
			-- ++(0,-8pt) node[below] {Discard $A'_1B'_1$};
		}]
		\push{A_1} & \ctrl{1} &           & \push{A'_1}                   &[78pt] \push{B'_1}\setwiretype{n} & \setwiretype{q}             & \ctrl{1}                  & \push{B_1}\\
		\push{A_2} & \targ{}  & \meter{Z} & \push{s_A}\setwiretype{c}    &        \push{s_B}\setwiretype{n}   & \meter{Z}\setwiretype{c}    & \targ{}\setwiretype{q}    & \push{B_2}
	\end{quantikz}
	\caption{One bilateral parity check. Alice and Bob communicate their target measurement outcomes $s_A,s_B$ and keep the control pair $A'_1B'_1$ if $s_A\oplus s_B=0$.}
	\label{fig:bstep}
\end{figure}
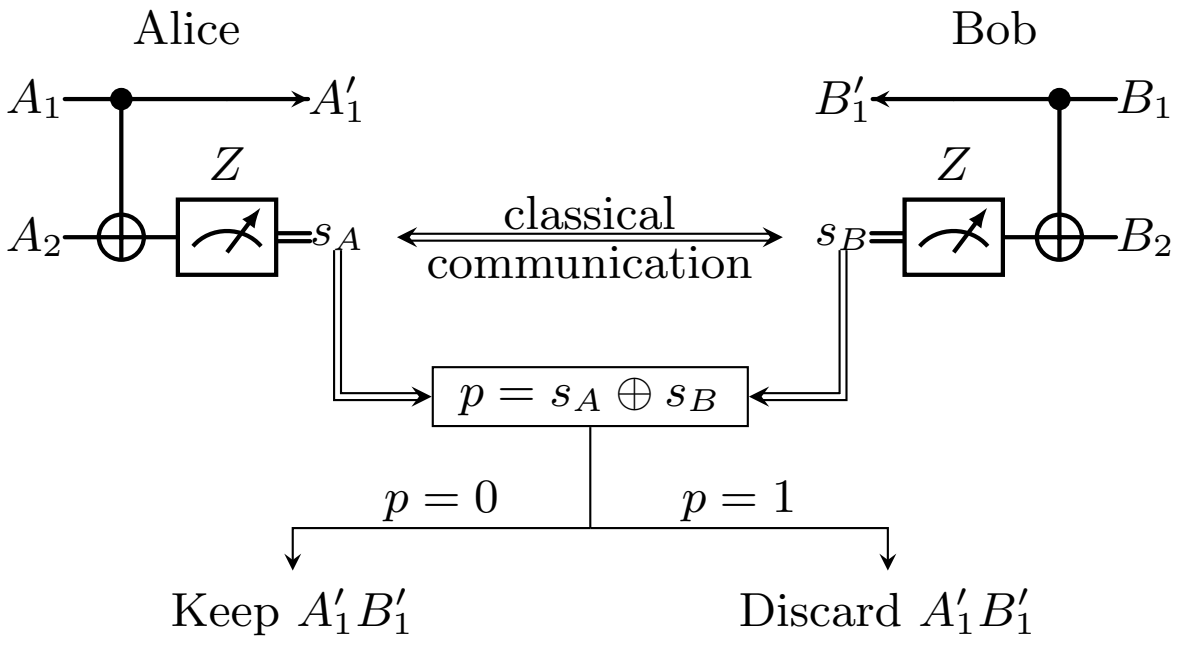

To prove Theorem~\ref{thm:quantum}, apply a local Pauli operation so that $q_0$ is the largest Bell probability. Write
\begin{equation}
	\begin{split}
		a&=q_0+q_z,\qquad b=q_x+q_y,\\
		c&=q_0-q_z,\qquad d=q_x-q_y.
	\end{split}
	\label{eq:bell-abcd}
\end{equation}
For an entangled Bell-diagonal input $q_0>1/2$, so
\begin{equation}
	c-b=2q_0-1>0 .
	\label{eq:entgap}
\end{equation}
For input Bell labels $(u,v),(u',v')$, the target bit label becomes $u\oplus u'$ and the control phase label becomes $v\oplus v'$. Thus $N-1$ successful checks select $N$ inputs with identical bit labels and leave the parity of their phase labels on the retained pair. Each successful check gives a common target bit that is uniform for every accepted pair of Bell labels. The weights below therefore hold for every successful public record. The success probability and the normalized Bell weights are the $B_N$ expressions of Ranade and Alber~\cite{RanadeAlber2006},
\begin{equation}
	\begin{aligned}
		P_N &= a^N+b^N,\\
		2P_N(r_0^{(N)},r_z^{(N)})&=(a^N+c^N,a^N-c^N),\\
		2P_N(r_x^{(N)},r_y^{(N)})&=(b^N+d^N,b^N-d^N).
	\end{aligned}
	\label{eq:bstepN}
\end{equation}
Here $a^N,b^N$ are the total weights in the two common-bit branches. Within each branch the difference between the weights of even and odd phase parity is $c^N$ or $d^N$, respectively.

Read the retained pair in $X$. In this basis the $x,z$ Pauli labels are exchanged. Let $a'=r_0^{(N)}+r_x^{(N)}$, $b'=1-a'$ and $c'=r_0^{(N)}-r_x^{(N)}$ in this basis. Equation~\eqref{eq:bstepN} gives
\begin{equation}
	\begin{aligned}
		P_N(a'-b')&=c^N+d^N,\\
		2P_N(c'-\tfrac12)&=c^N-d^N-2b^N .
	\end{aligned}
\end{equation}
For $b>0$, the ratio $c/b>1$ permits the finite choice
\begin{equation}
	N=\max\!\Bqty{2,\left\lceil\frac{\ln3}{\ln(c/b)}\right\rceil}.
	\label{eq:bstepchoice}
\end{equation}
This choice gives $c^N\ge3b^N$. Since $\abs{d}\le b$, the accepted pair satisfies $a'>b'$ and $c'\ge1/2$. The strict positive-rate condition of Theorem~\ref{thm:classical} follows,
\begin{equation}
	a'b'<\tfrac14\le(c')^2 .
	\label{eq:survivor-margin}
\end{equation}
For $b=0$, take $N=1$. The Bell weights in the $X$ readout basis are $(q_0,q_z,0,0)$, giving $(c')^2-a'b'=q_0(2q_0-1)>0$.

Count all $N$ pairs even if a block fails early. Blocks succeed independently with probability $P_N$, so at least $k_n=\lfloor nP_N/(2N)\rfloor$ pass with probability tending to one. The parties measure each surviving pair and use the first $k_n$ results. If fewer than $k_n$ blocks pass, they end the protocol without a key. Given the check records, the retained pairs are independent with the same Bell weights, and their purification covers Eve's side information. Theorem~\ref{thm:classical} gives a number of secret bits proportional to $k_n$ without a preshared key. Since $k_n/n$ tends to $P_N/(2N)>0$, so the rate per raw pair is positive.

Conversely, if $\max_\mu q_\mu\le1/2$, the partial transpose of $\rho_{\mathrm{Bell}}(\vec q)$ has eigenvalues $1/2-q_\mu$ up to order, so this state is separable~\cite{HorodeckiPPT1996}. For any separable input, Eve can measure her purification so that, given her outcome, Alice and Bob share a product state. At each fixed value $W=w$, their outputs remain independent given Eve's outcome and the public transcript, including the decision to accept. Eve's conditional entropy about Alice's key is then at most Bob's. Averaging over $w$ at fixed transcript $t$ bounds Bob's entropy advantage by $H(W\mid t)$ as in Eq.~\eqref{eq:transcript-advantage}. Averaging over accepted transcripts gives \(p_{\rm acc}H(W\mid T,\mathrm{acc})\le H(W)=m_n\). The correctness and secrecy bounds of Supplemental Sec. S4.1 then rule out positive net key growth under unrestricted LOCC~\cite{Curty2004}.

For independent copies of any known entangled two-qubit state, single-copy local filtering can produce a state of Bell fidelity greater than one half with nonzero probability~\cite{Horodecki1997}. Bilateral Pauli randomization preserves this fidelity and produces the Bell-diagonal input of Theorem~\ref{thm:quantum}. The filter's success probability contributes a positive factor to the yield per input pair.

\subsection{General attacks}
\label{sec:em-general}
Now consider Eve can correlate the $n$ raw pairs. We show below that the raw tests certify a common block length $N$ for the bilateral checks and fresh survivor tests certify a repetition length $L$ for classical key extraction.

\paragraph{Raw tests and bilateral checks.}
After independent public bilateral Pauli twirling, Alice and Bob compare outcomes on random test pairs. Each tested error rate estimates the total weight of the Bell labels giving the wrong parity in that basis. Sampling without replacement bounds these sums on the untested pairs. The parties require the same Bell weight to exceed one half by a fixed margin for every compatible distribution. Separable pairs have Bell fidelity at most one half, so this certifies entanglement. A local Pauli relabels the target as $q_0$.

At the target raw rates the $Z$ test fixes $b$, and $c-b=2q_0-1$ gives a common lower bound $c\ge c_{\min}>b$. To leave room for the survivor tests, choose $N\ge2$ with $c_{\min}^N>5b^N$. For independent draws, Eq.~\eqref{eq:bstepN} predicts survivor bit- and phase-error rates $b'$ and $b^N/P_N$ in the final $X$ key basis. Since $|d|\le b$,
\begin{equation}
b'+2\frac{b^N}{P_N}
=\frac12-\frac{c^N+d^N-4b^N}{2P_N}<\frac12 .
\end{equation}
Since $b$ fixes the phase-error prediction, choose limits $e_b,e_p$ strictly above the respective predictions with $e_b+2e_p<1/2$. The parties proceed if every distribution compatible with the raw sample predicts errors below both limits.

The parties shuffle the untested pairs into blocks of $N$ and keep the control if all checks pass. Averaging over the public Paulis gives a mixture of possibly correlated Bell strings. For any such string, independent draws of positions with replacement sample its empirical Bell frequencies. All $N$ bit flags agree with probability $P_N=a^N+b^N$. A shuffled block has this law conditional on distinct positions. At fixed $N$ the chance of a repeat vanishes even over two blocks as the string grows. Their joint pass probability approaches $P_N^2$, so the pass indicators have vanishing covariance and the pass fraction concentrates around $P_N$. Counting passes with each output label and dividing by the pass fraction gives the survivor weights in Eq.~\eqref{eq:bstepN} up to vanishing fluctuations.

In either grouping, from $B$ blocks of length $J$ keep $\lfloor B/2^J\rfloor$ successes chosen uniformly. If fewer pass, the protocol ends without a key. Here $J=N$ and $P_N\ge2^{1-N}$, leaving room for fluctuations. A fresh public twirl on the controls amounts to relabelling subsequent outcomes. Random $X,Z$ samples must certify $e_b,e_p$ for the remaining controls. Both tests use fixed sampling fractions and shrinking confidence intervals with vanishing failure probability.

\paragraph{Classical extraction and secrecy.}
The parties measure the remaining pairs in $X$ and shuffle the bits into blocks of length $L$. Alice announces the parities of her first bit with the others. If all match his own, Bob announces acceptance and both keep their first bit. This accepts all-zero and all-one bit-error patterns, with a wrong output only in the latter case. The equivalent virtual B checks retain the parity of the input phase flags.

At fixed $L$ the same grouping argument gives the independent-draw predictions. Given acceptance, $u_L$ is the probability that the retained bits disagree and $v_L$ the probability of a phase error on the virtual output pair. In the repetition-code key basis,
\begin{equation}
	u_L=\frac{b^L}{a^L+b^L},\qquad
	1-2v_L=\frac{c^L+d^L}{a^L+b^L}.
	\label{eq:virtual-basis-errors}
\end{equation}
Since $a^L+b^L\ge2^{1-L}$, the selection rule with $J=L$ leaves a number of accepted bits proportional to $n$ after testing and both groupings.

The tests give $b\le e_b$ and $a=1-b\ge1-e_b$, so $b/a\le U=e_b/(1-e_b)$. The weight $p_z$ of a phase error alone is at most $e_p$. Among matching bits the phase-error probability is $p_z/a$, so the phase imbalance obeys $c/a=1-2p_z/a\ge G=1-2e_p/(1-e_b)$. The condition $1-e_b-2e_p>1/2\ge\sqrt{e_b(1-e_b)}$ gives $G^2>U$ and hence $c^2>ab$, as in Theorem~\ref{thm:classical}. For even $L$, Eq.~\eqref{eq:virtual-basis-errors} gives $u_L\le U^L$ and $1-2v_L\ge G^L/2$ since $d^L\ge0$. Using $1-h_2(v)\ge(1-2v)^2/(2\ln2)$ yields the following bound per accepted bit
\begin{equation}
\label{a9}
1-h(u_L)-h(v_L)\ge\frac{G^{2L}}{8\ln2}-O(LU^L).
\end{equation}
Since $U<G^2$, all sufficiently large even $L$ give a positive rate throughout the test region. For local bounds, a finite cover gives one $L$ on the compact family, with code rates set by the region containing the observed confidence interval.

Eve holds the discarded systems and all public records, including the Pauli choices averaged over for counting, the test results, parities, and retained positions. The parties draw a random CSS code with syndrome rates above the worst compatible logical error entropies, allowing for statistical fluctuations. The CSS margin gives a fixed key length proportional to $n$ with vanishing acceptance-weighted Bell-pair infidelity~\cite[Sec.~7]{GottesmanLo2003}. Measuring ideal Bell pairs gives identical uniform bits independent of Eve and the transcript. The fidelity bound therefore gives vanishing acceptance-weighted correctness and secrecy errors uniformly over attacks~\cite{ShorPreskill2000}. The checks in the key basis and CSS extraction can be implemented classically after readout~\cite[Theorem~6]{GottesmanLo2003}. On inputs whose raw sample rates converge in probability to the target, the protocol delivers this rate with probability tending to one.

If all four raw Bell weights are known and none exceeds one half, the corresponding Bell-diagonal state is a compatible separable source. For BB84 with bit and phase error $e_b,e_p\le1/2$, $q_0\ge1-e_b-e_p$ suffices when $e_b+e_p<1/2$. Otherwise $(1-e_b-e_p,e_b,0,e_p)$ is a compatible separable Bell distribution. The equal-error threshold is $1/4$.

These bounds concern the unfiltered data. With the local filter of Appendix~\ref{sec:em-independent}, the parties filter before twirling, announce which pairs pass, and test the retained pairs. The net rate per original pair is positive if a fixed positive fraction passes with probability tending to one and the filtered test rates converge to a target satisfying the Bell-weight margin.

\section{Six-state thresholds}
\label{sec:em-six-state}
When both parties measure $\ket{\Phi_{00}}$ in $Y$, their bits are opposite. Bob therefore flips his recorded bit so that the ideal bits agree. The disagreement rate after this flip is $e_Y=q_x+q_z$, which together with Eq.~\eqref{eq:bb84-errors} fixes all four weights. For equal errors $e_b=e_p=e_Y=e$, they are $q_0=1-3e/2$ and $q_x=q_y=q_z=e/2$.

In the prescribed key basis the gap in Theorem~\ref{thm:classical} is $(1-2e)^2-e(1-e)=1-5e+5e^2$. On $0\le e\le1/2$ it is positive precisely for $e<(5-\sqrt5)/10$. Below this threshold, the three raw tests give the information needed
for the classical extraction step of Appendix~\ref{sec:em-general}.
Use the sifted $Z$ bits for key generation. At the target error rates,
$a=1-e$, $b=e$, $c=1-2e$, and $d=0$. Setting $U=b/a$ and $G=c/a$,
Eq.~\eqref{eq:virtual-basis-errors} gives
\begin{equation}
\label{a10}
 u_L=\frac{U^L}{1+U^L},\qquad
 1-2v_L=\frac{G^L}{1+U^L}.
\end{equation}
Since $c^2>ab$ is equivalent to $G^2>U$, the entropy bound in
Eq.~\eqref{a9} gives a positive CSS rate for some finite even $L$.
At this fixed $L$, the rate remains positive throughout a sufficiently
small neighborhood of the three tested error rates. The random-grouping
and CSS security argument of Appendix~\ref{sec:em-general} therefore
attains Chau's threshold against general attacks~\cite{Chau2002}.
At and above the threshold, the compatible independent Pauli attack is invariant under permutations of the three axes. Conditional on the announced bases, each round is equivalent to $Z$ readout up to an isometry on Eve and, for CQ or QC, a rotation at the quantum end. The converse of Theorem~\ref{thm:classical} and the simulation in Eq.~\eqref{eq:onesidedequality} then cover joint processing of all sifted bits. For QQ, the three raw tests determine the Bell probabilities even when the error rates differ. If $\max_\mu q_\mu>1/2$, a local Pauli relabels this component as $q_0$ and Appendix~\ref{sec:em-general} gives a positive net rate on compatible inputs with security against arbitrary attacks. If all four weights are at most $1/2$, the Bell-diagonal state with those weights is a compatible separable source. For equal error rates the largest weight is $q_0=1-3e/2$, so bilateral two-qubit checks attain the LOCC threshold of $1/3$.

% Include works cited only in the Supplemental Material in the Letter's bibliography.
\nocite{BenOr2005,RennerKoenig2005,Hirche2026}

\clearpage
\endgroup
\onecolumngrid
\pagestyle{plain}
\setcounter{page}{1}\renewcommand{\thepage}{S\arabic{page}}
\phantomsection
\hypertarget{supplement.start}{}
\pdfbookmark[0]{Supplemental Material}{supplement.bookmark}
\begin{center}
  {\large\bfseries Supplemental Material for ``Tight error tolerance thresholds for quantum key distribution''\par}
\end{center}
\setcounter{secnumdepth}{2}
\setcounter{tocdepth}{2}
\setcounter{section}{0}\renewcommand{\thesection}{S\arabic{section}}
\renewcommand{\thesubsection}{\thesection.\arabic{subsection}}
\makeatletter
\renewcommand{\p@subsection}{}
% Keep a separate contents list for the supplemental material.
\let\qkd@addtocontents\addtocontents
\def\qkd@toc{toc}
\renewcommand{\addtocontents}[2]{%
  \def\qkd@ext{#1}%
  \ifx\qkd@ext\qkd@toc
    \qkd@addtocontents{smt}{#2}%
  \else
    \qkd@addtocontents{#1}{#2}%
  \fi}
\makeatother
\counterwithout*{equation}{section}
\setcounter{equation}{0}\renewcommand{\theequation}{S\arabic{equation}}
\renewcommand{\theHequation}{supp.\arabic{equation}}
\setcounter{figure}{0}\renewcommand{\thefigure}{S\arabic{figure}}
\renewcommand{\theHfigure}{supp.\arabic{figure}}
\renewcommand{\theHsection}{supp.\arabic{section}}
\setcounter{lemma}{0}\renewcommand{\thelemma}{S\arabic{lemma}}
\renewcommand{\theHlemma}{supp.\arabic{lemma}}
\setcounter{corollary}{0}\renewcommand{\thecorollary}{S\arabic{corollary}}
\renewcommand{\theHcorollary}{supp.\arabic{corollary}}

We prove the converse in Theorem~\ref{thm:classical} of the main text for arbitrary classical processing of the prescribed $Z$-basis outcomes, including protocols that use preshared randomness. Chau~\cite{Chau2002} established the sufficient condition for a positive key rate. With Bell probabilities $\vec q=(q_0,q_x,q_y,q_z)$ and bit labels chosen so that $q_x+q_y\leq 1/2$, the converse states that
\begin{equation}
  (q_0-q_z)^2 \leq (q_x+q_y)(q_0+q_z) \implies R_{\mathrm{CC}}^Z(\vec q)=0.
  \label{eq:s-classical-criterion}
\end{equation}

\begin{figure}[!h]
\centering
\begin{tikzpicture}[
  font=\small,
  box/.style={draw=blue!35!black,rounded corners=2pt,line width=0.55pt,
    align=center,inner xsep=5pt,inner ysep=5pt},
  comparison/.style={box,fill=blue!3,text width=0.43\linewidth,minimum height=14mm},
  connection/.style={draw=blue!45!black,line width=0.65pt},
  implies/.style={connection,-{Stealth[length=2mm]}}
]
  \node[comparison] (eve) {
    \textbf{Eve to the erasure observer} \enspace (Sec.~\ref{sec:s-erasure-channel})\\[2pt]
    \mbox{$H(U_j\mid E^n,w,t)\le H(U_j\mid L,w,t)$}\\[2pt]
    $\varepsilon_z\ge s_z^2$ on each branch (Lemma~\ref{lem:s-erasure-comparison}, Sec.~\ref{sec:s-erasure-proof}).
  };
  \node[comparison,right=7mm of eve] (bob) {
    \textbf{Erasure observer to Bob} \enspace (Sec.~\ref{sec:s-condition-ind})\\[2pt]
    \mbox{$H(U_j\mid L,w,t)\le H(U_j\mid V_B,w,t)$}\\[2pt]
    Alice's and Bob's data are independent given $L,w,t$.
  };
  \coordinate (join) at ($(eve.south)!0.5!(bob.south)+(0,-3mm)$);
  \draw[connection] (eve.south) |- (join) -| (bob.south);
  \node[box,fill=blue!6,below=5mm of join,text width=0.91\linewidth] (bounds) {
    \textbf{The final key on acceptance} \enspace (Sec.~\ref{sec:s-entropy-epsilon}, Eq.~\eqref{eq:s-accepted-key-bounds})\\[3pt]
    \begin{tabular}{@{}l@{\hspace{2em}}l@{}}
      $(1-\epsilon_s)\ell-g(\epsilon_s)$ & \\
      $\quad\le H_\Omega(K_A\mid E^n,T)$
        & Secrecy (Eq.~\eqref{eq:s-secret})\\
      $\quad\le H_\Omega(K_A\mid V_B,W,T)+H_\Omega(W\mid T)$
        & Entropy chain rule and averaging (Eq.~\eqref{eq:s-entropy-bound-averaged})\\
      $\quad\le h(\epsilon_c)+\epsilon_c\ell+H_\Omega(W\mid T)$
        & Correctness (Fano's inequality, Eq.~\eqref{eq:s-fano})
    \end{tabular}
  };
  \draw[implies] (join) -- (bounds.north);
  \node[box,below=5mm of bounds,text width=0.91\linewidth] (rate) {
    \textbf{Account for the preshared randomness} \enspace
    \mbox{$p_{\rm acc}H_\Omega(W\mid T)\le H(W)=m_n$}\\[2pt]
    \mbox{$m_n(1-p_{\rm acc}+\epsilon_c+\epsilon_s)=o(n)
      \quad\Longrightarrow\quad \ell_n\le m_n+o(n)
      \quad\Longrightarrow\quad R_{\mathrm{CC}}^Z(\vec q)=0$}.
  };
  \draw[implies] (bounds.south) -- (rate.north);
\end{tikzpicture}
\caption{Proof of the fixed-readout converse under Eq.~\eqref{eq:s-classical-criterion}.
The top row fixes the seed $w$ and transcript $t$ after any round $j$. The erasure record $L=(R,X_{\bar R})$ specifies the erased positions and the visible bits. For the final key $K_A$, we average over $w$ given $t$ and then over accepted transcripts. $H_\Omega$ denotes entropy conditioned on acceptance, $h$ is binary entropy, and $g(x)=(1+x)h(x/(1+x))$. The last row takes $p_{\rm acc}\to1$ and $\epsilon_c,\epsilon_s\to0$.}
\label{fig:s-converse-flow}
\end{figure}
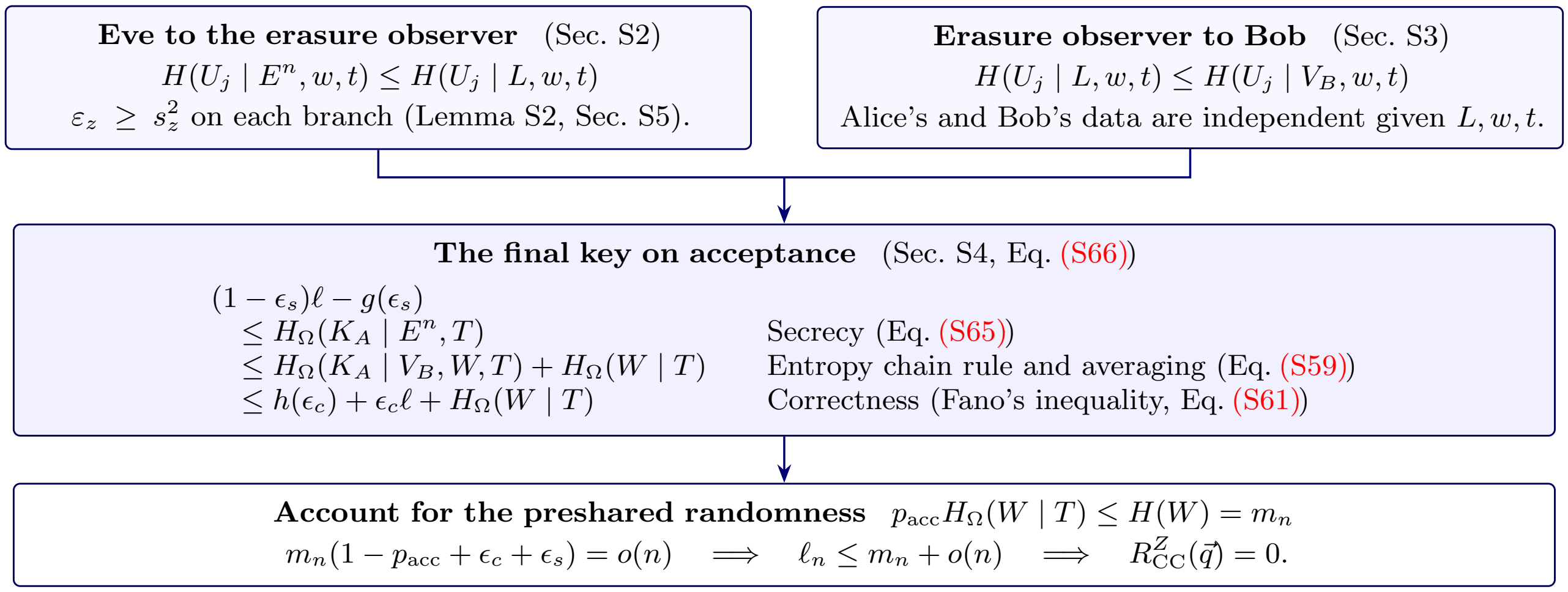

The proof compares Eve's and Bob's uncertainties about the same candidate key. After any round $j$ of public discussion, let $U_j$ be any finite-valued key Alice can compute and let $t$ be the public transcript so far. In the model of Sec.~\ref{sec:s-model}, Eve holds the quantum system $E^n$, while Bob holds his measurement outcomes and private randomness $V_B$ together with the preshared randomness $W$. For every such $t$ of positive probability, we show that
\begin{equation*}
 H(U_j\mid E^n,t)-H(U_j\mid V_B,W,t)\le H(W\mid t).
\end{equation*}
Thus Eve's uncertainty can exceed Bob's by at most the entropy that remains in the preshared randomness after the public messages. Figure~\ref{fig:s-converse-flow} shows how this bound limits the length of the final key.

Section~\ref{sec:s-erasure-channel} bounds Eve's uncertainty using a classical observer who sees Alice's string through an erasure channel. The channel erases every disagreement and an equal probability mass of agreements. At fixed $W=w$ and transcript $t$, the observer's uncertainty about Alice's key is an upper bound on Eve's. On an erased position Alice's and Bob's bits are independent and uniform, and on a revealed position both bits are known. Section~\ref{sec:s-condition-ind} shows that Alice's and Bob's local data remain independent after every round when the observer's record, $w$, and the transcript so far are fixed. The observer's uncertainty is therefore at most Bob's at fixed $w,t$. Averaging over $w$ given $t$ and applying the entropy chain rule gives the bound above.

Section~\ref{sec:s-entropy-epsilon} relates these uncertainties to the correctness and secrecy errors on acceptance. As the errors vanish, Bob's uncertainty per output key bit tends to zero and Eve's tends to one. For any distribution of the preshared randomness, $\ell_n\le m_n+o(n)$ follows when its entropy $m_n=H(W)$ times the sum of the abort probability and the two errors is $o(n)$.

Section~\ref{sec:s-erasure-proof} gives a self-contained proof of Lemma~\ref{lem:s-erasure-comparison}, which Sec.~\ref{sec:s-erasure-channel} applies one signal at a time. Consider a binary-input pure-state channel whose two outputs have overlap magnitude $s$ and a binary erasure channel with erasure probability $\varepsilon$. The pure-state output leaves at most as much uncertainty about a correlated classical variable as the erasure output does, for every input and quantum reference system, if and only if $\varepsilon\ge s^2$.

\clearpage
\begingroup
\makeatletter
\let\qkd@starttoc\@starttoc
\def\@starttoc#1{\qkd@starttoc{smt}}
\tableofcontents
\makeatother
\endgroup

\section{Source, classical protocols, and security}
\label{sec:s-model}

We specify the Bell-diagonal attack used in the converse and define security and net key rate for protocols with public discussion and preshared randomness.

\paragraph{Source and Eve's attack.} We consider an i.i.d.\ Bell-diagonal attack performed by Eve. We denote the Bell basis as
\begin{equation}
 \ket{\Phi_{uv}}=(I\otimes X^u Z^v)\frac{\ket{00}+\ket{11}}{\sqrt{2}},
  \qquad u,v\in\{0,1\}.
\label{s-bell-def}
\end{equation}
In each round, Eve distributes two qubits between Alice and Bob with the same Bell diagonal state
\begin{equation}
  \rho_{\mathrm{Bell}}(\vec q)
  =\sum_{u,v}q_{uv}\ketbra{\Phi_{uv}}.
  \label{eq:s-bell-representative}
\end{equation}
The Bell distribution is written as a vector $\vec q=(q_0,q_x,q_y,q_z)=(q_{00},q_{10},q_{11},q_{01}).$ The Bell-diagonal qubit pair is stored in Alice's and Bob's quantum registers $A$ and $B$, respectively, while Eve holds the purification to the state in her quantum register $E$. The pure state is denoted as
\begin{equation}
  \ket{\psi}_{ABE}
  =\sum_{u,v}\sqrt{q_{uv}}\ket{\Phi_{uv}}_{AB}\ket{e_{uv}}_E.
  \label{eq:s-purified-state}
\end{equation}
After $n$ rounds of quantum state distribution, the final joint state is $\ket{\psi}_{ABE}^{\otimes n}$. Eve may retain all her systems $E^n$ until the public discussion ends and apply arbitrary joint operations chosen according to information revealed by public transcript.

If the original bit-error probability exceeds $1/2$, flipping Bob's $Z$-basis bit interchanges $q_0$ with $q_x$ and $q_z$ with $q_y$. We use the relabeled probabilities throughout. For the converse we assume
\begin{equation}
 (q_0-q_z)^2\leq(q_0+q_z)(q_x+q_y),
 \qquad q_x+q_y\leq\frac12.
 \label{eq:s-converse-condition}
\end{equation}

\paragraph{State after the prescribed measurements.} Alice and Bob measure each qubit in the $Z$ basis using trusted devices. For each pair, the resulting classical--classical--quantum state is
\begin{equation}
 \omega_{XYE}=\sum_{x,y\in\{0,1\}}p_{xy} \ketbra{x,y}_{XY}
                    \otimes\ketbra{\xi_{xy}}_E.
 \label{eq:s-ccq}
\end{equation}
The probability distribution is
\begin{equation}
 (p_{00},p_{01},p_{10},p_{11})=\qty(\frac{q_0+q_z}{2},\frac{q_x+q_y}{2},\frac{q_x+q_y}{2},\frac{q_0+q_z}{2}).
 \label{eq:s-outcome-prob}
\end{equation}
For measurement result $(x,y)$, Eve's conditional state is
\begin{equation}
 \begin{aligned}
 \ket{\xi_{00}}=\frac{\sqrt{q_0}\ket{e_{00}}+\sqrt{q_z}\ket{e_{01}}}{\sqrt{q_0+q_z}},\quad
 \ket{\xi_{11}}=\frac{\sqrt{q_0}\ket{e_{00}}-\sqrt{q_z}\ket{e_{01}}}{\sqrt{q_0+q_z}},\\
 \ket{\xi_{01}}=\frac{\sqrt{q_x}\ket{e_{10}}+\sqrt{q_y}\ket{e_{11}}}{\sqrt{q_x+q_y}},\quad
 \ket{\xi_{10}}=\frac{\sqrt{q_x}\ket{e_{10}}-\sqrt{q_y}\ket{e_{11}}}{\sqrt{q_x+q_y}}.
 \end{aligned}
 \label{eq:s-eve-conditional-state}
\end{equation}
Here and below, the formulas for the normalized states on the bit-error branch ($x\ne y$) apply when $q_x+q_y>0$. If $q_x+q_y=0$, this branch has zero probability, and we set $\ket{\xi_{01}}=\ket{e_{10}}$ and $\ket{\xi_{10}}=\ket{e_{11}}$ by convention. Since \(\{\ket{e_{ab}}\}_{a,b\in\{0,1\}}\) is an orthonormal basis of \(\mathcal H_E\) restricted to the relevant four-dimensional subspace, we may identify \(\mathcal H_E\) with \(\mathcal H_O\otimes\mathcal H_Q\), where \(\mathcal H_O\simeq\mathcal H_Q\simeq\mathbb C^2\), via the unitary map
\begin{equation}
 V:\mathcal H_E\longrightarrow\mathcal H_O\otimes\mathcal H_Q,
 \qquad
 V\ket{e_{ab}}=\ket{a}_O\otimes\ket{b}_Q.
\label{eq:s-eve-unitary}
\end{equation}
Eve's conditional states then admit the decomposition
\begin{equation}
 V\ket{\xi_{xy}}
 =\ket{x\oplus y}_O\otimes\ket{\psi_x^{x\oplus y}}_Q,
 \label{eq:s-eve-decomposition}
\end{equation}
where
\begin{equation}
 \ket{\psi_x^0}
 =\frac{\sqrt{q_0}\ket{0}+(-1)^x\sqrt{q_z}\ket{1}}
 {\sqrt{q_0+q_z}},\quad
 \ket{\psi_x^1}
 =\frac{\sqrt{q_x}\ket{0}+(-1)^x\sqrt{q_y}\ket{1}}
 {\sqrt{q_x+q_y}}.
\label{eq:s-eve-qregister}
\end{equation}
Consequently, the joint classical–quantum state after Alice's and Bob's measurements can equivalently be written in a form that splits Eve's quantum register into two registers
\begin{equation}
 \rho_{XYOQ}
 =\sum_{x,y\in\{0,1\}}\Pr(x,y)
 \ketbra{xy}_{XY}
 \otimes\ketbra{x\oplus y}_O
 \otimes\ketbra{\psi_x^{x\oplus y}}_Q.
 \label{eq:s-new-joint-state}
\end{equation}
We define the bit-error random variable \(Z=X\oplus Y\), then \(O\) is a classical register storing the bit-error information, which Eve can read without disturbing the joint state, whereas \(Q\) stores her remaining quantum side information about \(X\) conditional on \(O\). Eve's quantum side information $E^n$ can thus be characterized as her knowledge of the classical bit error string $Z^n$ and her remaining register $Q^n$.

The input to classical processing is $\omega_{XYE}^{\otimes n}$, with classical bit strings $X^n$ and $Y^n$.

\paragraph{Interactive classical processing.} A protocol $\Pi_n$ may depend on $n$ and $\vec q$. Alice and Bob may have private random tapes $S_A,S_B$, a public random seed $S_{\rm pub}$, and preshared randomness $W$. These four variables are mutually independent and jointly independent of the source and Eve. Both parties know $W$, and Eve initially knows only its distribution. We denote the entropy of the preshared randomness by $m_n=H(W)$ and deduct this cost from the output key length.

The public channel is authenticated. Eve reads every message and cannot modify it. We denote the whole public transcript as $T$, and at the $j$-th round of classical communication, the message is $M_j$. Write $T_{\leq 0}=S_{\rm pub}$ and $T_{\leq j}=(S_{\rm pub},M_1,\ldots,M_j)$ for positive integer $j$. At each nonterminal prefix $T_{\leq j-1}$, the public protocol specifies the next sender $\chi_j$ using current public information $T_{\leq j-1}$. The message is an arbitrary finite bit string of the form
\begin{equation}
 M_j=
 \begin{cases}
 A_j(X^n,S_A,W,T_{\leq j-1}),&\chi_j=A,\\
 B_j(Y^n,S_B,W,T_{\leq j-1}),&\chi_j=B .
 \end{cases}
 \label{eq:s-message}
\end{equation}
All local maps are deterministic once their arguments are fixed. Publicly observable choices, including message lengths, selections, stopping decisions and abort announcements, are part of the record. The protocol terminates almost surely after $J_n$ messages, with complete transcript $T=T_{\leq J_n}$. We write $V_B=(Y^n,S_B)$.

\paragraph{Acceptance, correctness, and secrecy.} The transcript determines a common acceptance event $\Omega_n$ of probability $p_{\rm acc}^{(n)}$. On abort both parties output $\perp$. On acceptance they output strings of a prescribed length $\ell_n$,
\begin{equation}
 K_A=\kappa_A(X^n,S_A,W,T),\qquad
 K_B=\kappa_B(V_B,W,T),\qquad
 K_A,K_B\in\{0,1\}^{\ell_n}.
 \label{eq:s-keys}
\end{equation}
Let $F=E^nT$ and let $\rho_{K_AK_BF\mid\Omega_n}$ be the normalized joint state conditioned on $\Omega_n$ when $p_{\rm acc}^{(n)}>0$. With $\tau_\ell=2^{-\ell}I_{2^\ell}$, define the conditional errors of correctness and secrecy
\begin{equation}
 \begin{aligned}
 \epsilon_c^{(n)}&=\Pr(K_A\ne K_B\mid\Omega_n),\\
 \epsilon_s^{(n)}&=\frac{1}{2}\norm{\rho_{K_AF\mid\Omega_n}-\tau_{\ell_n}\otimes\rho_{F\mid\Omega_n}}_1 .
 \end{aligned}
 \label{eq:s-errors}
\end{equation}
Here $\norm{D}_1=\Tr\sqrt{D^\dagger D}$. The secrecy test includes all accepted transcripts with their conditional probabilities. The sum of the two errors, multiplied by $p_{\rm acc}^{(n)}$, bounds the trace distance to an ideal protocol with the same abort branch and a uniform shared key independent of $F$ on acceptance~\cite{BenOr2005,RennerKoenig2005}.

\paragraph{Asymptotic security and rate.} For a fixed Bell distribution $\vec q$, a sequence of protocols $\{\Pi_n\}$ is called asymptotically secure if, when applied to the source $\omega_{XYE}^{\otimes n}$ specified above,
\begin{equation}
 p_{\rm acc}^{(n)}\longrightarrow1,\qquad
 \epsilon_c^{(n)}\longrightarrow0,\qquad
 \epsilon_s^{(n)}\longrightarrow0 .
 \label{eq:s-asymptotic}
\end{equation}

The main text defines the guaranteed net key rate as
\begin{equation}
 R_{\mathrm{CC}}^Z(\vec q)
 =\sup_{\{\Pi_n\}}\liminf_{n\to\infty}\frac{\ell_n-m_n}{n}.
 \label{eq:s-cc-rate-with-secret}
\end{equation}

The supremum runs over protocol sequences that are asymptotically secure on every source in $\mathcal F(\vec q)$ and satisfy, on each such source,
\begin{equation*}
 m_n\bigl(1-p_{\rm acc}^{(n)}+\epsilon_c^{(n)}+\epsilon_s^{(n)}\bigr)=o(n).
\end{equation*}
Every admissible sequence must work on the Bell-diagonal source, so an upper bound on this source suffices to prove the following lemma.

\begin{lemma}[Necessity for fixed-readout criterion]
\label{lem:s-classical-weakened}
Let $\vec q$ be a Bell distribution with bit labels chosen so that $q_x+q_y\leq 1/2$. Under general classical postprocessing of the prescribed $Z$-basis measurement outcomes, the guaranteed net key rate satisfies
\begin{equation}
  (q_0-q_z)^2 \leq (q_x+q_y)(q_0+q_z) \implies R_{\mathrm{CC}}^Z(\vec q)=0.
  \label{eq:s-classicalcriterion}
\end{equation}
\end{lemma}

\section{Reduction to erasure channels}
\label{sec:s-erasure-channel}

For each fixed preshared seed and accepted transcript, we show that Eve's uncertainty about Alice's key is at most that of an observer who sees Alice's string through an erasure channel.

\subsection{Eve's conditional states and the erasure observer}

Fix a shared-seed value $W=w$ of positive probability. Independence of the seed leaves the IID source and Eve's conditional channels unchanged. The distribution of the transcript and Alice's output can depend on $w$. We first compare the two observers at fixed $w$ and later average over $\Pr(W=w\mid T=t)$.

We study Eve's uncertainty about Alice's final key, quantified by the conditional entropy $H(K_A\mid E^n,T=t,W=w)$ for each accepted transcript $t$ of positive conditional probability. By the decomposition of Eve's register in Eq.~\eqref{eq:s-eve-decomposition}, and since $O^n$ is a classical register storing the bit-error string $Z^n=X^n\oplus Y^n$, we have
\begin{equation}
 H(K_A\mid E^n,T=t,W=w)
 =\sum_{z\in\{0,1\}^n}\Pr(Z^n=z\mid T=t,W=w)
 H(K_A\mid Q^n,Z^n=z,T=t,W=w).
 \label{eq:s-entropy-decomposition}
\end{equation}
It therefore suffices to study the conditional entropy $H(K_A\mid Q^n,Z^n=z,T=t,W=w)$ for fixed $z$ and $t$.

Conditioned on $Z^n=z$ and $T=t$, the joint state of Alice's key, her measurement outcomes, and Eve's remaining quantum register is
\begin{equation}
 \omega_{K_AX^nQ^n\mid z,t,w}
 =\sum_{k,x}\Pr(K_A=k,X^n=x\mid z,t,w)
 \ketbra{k,x}_{K_AX^n}
 \otimes\bigotimes_{i=1}^n\ketbra{\psi_{x_i}^{z_i}}_{Q_i}.
 \label{eq:s-conditional-cq-state}
\end{equation}
Indeed, conditioned on $X^n=x$ and $Z^n=z$, Eve's quantum state is independent of $W$, the private randomness, and the public discussion. Although conditioning on $t$ may introduce correlations among the components of $X^n$, the quantum state conditioned on $x$ and $z$ retains its product structure.

We may thus interpret Eve's register $Q^n$ as the output of a product of binary-input pure-state channels. For each $b\in\{0,1\}$, define the channel $\mathcal P_b$ by
\begin{equation}
 \mathcal P_b:\ketbra{x}_X\longmapsto
 \ketbra{\psi_x^b}_Q,\qquad x\in\{0,1\}.
 \label{eq:s-pure-state-channel}
\end{equation}
The absolute overlaps of the two output states are
\begin{equation}
 s_0=\abs{\braket{\psi_0^0}{\psi_1^0}}
     =\frac{\abs{q_0-q_z}}{q_0+q_z},\quad
     s_1=\abs{\braket{\psi_0^1}{\psi_1^1}}
     =\frac{\abs{q_x-q_y}}{q_x+q_y}.
 \label{eq:s-channel-overlaps}
\end{equation}
When $q_x+q_y=0$, our convention gives $\ket{\psi_x^1}=\ket{x}$ and hence $s_1=0$. For fixed $z$, Eve's conditional state is therefore obtained by applying the product channel
\begin{equation}
 \mathcal P^{(z)}=\bigotimes_{i=1}^n\mathcal P_{z_i}
 \label{eq:s-product-pure-state-channel}
\end{equation}
to the classical input $X^n$ distributed according to $\Pr(X^n\mid z,t,w)$, with $K_A$ retained.

To upper-bound Eve's conditional entropy, we introduce an auxiliary classical observer whose information is obtained through binary erasure channels.

Let $R\subseteq[n]$ be a random set of erased positions, constructed by independently including each position $i$ in $R$ conditioned on the bit-error string $Z^n$, with probabilities
\begin{equation}
 \begin{aligned}
 \Pr(i\in R\mid Z_i=0)&=\varepsilon_0\equiv\frac{q_x+q_y}{q_0+q_z},\\
 \Pr(i\in R\mid Z_i=1)&=\varepsilon_1\equiv1.
 \end{aligned}
 \label{eq:s-erasure-probabilities}
\end{equation}
The randomness used to generate $R$ is independent of the source and the protocol. Write $\bar R=[n]\setminus R$. The auxiliary observer receives the erasure set $R$ and the unerased substring $X_{\bar R}$.

For fixed $Z^n=z$, the record $(R,X_{\bar R})$ can equivalently be viewed as the output of a product of binary erasure channels
\begin{equation}
 \mathcal E^{(z)}
 =\bigotimes_{i=1}^n\mathcal E_{\varepsilon_{z_i}},
 \label{eq:s-product-erasure-channel}
\end{equation}
where a binary erasure channel $\mathcal E_\varepsilon$ with erasure probability $\varepsilon\in[0,1]$ is defined by
\begin{equation}
 \mathcal E_\varepsilon:\ketbra{x}_X\longmapsto
 (1-\varepsilon)\ketbra{x}_L+\varepsilon\ketbra{?}_L.
 \label{eq:s-erasure-channel}
\end{equation}
Here $\{\ket{0},\ket{1},\ket{?}\}$ is an orthonormal basis of the classical output register $L$, with $?$ denoting an erasure.

\subsection{Entropy comparison for a block of signals}

The following lemma compares the information retained by a binary-input pure-state channel and a binary erasure channel in the presence of a quantum reference.

\begin{lemma}[Reference-assisted pure-state--erasure comparison]
\label{lem:s-erasure-comparison}
Let $\mathcal P$ be a binary-input pure-state channel $x\mapsto\ketbra{\psi_x}$ with absolute overlap $s=\abs{\braket{\psi_0}{\psi_1}}$, and let $\mathcal E_\varepsilon$ be a binary erasure channel with erasure probability $\varepsilon$.

Consider an arbitrary classical--classical--quantum state
\begin{equation}
 \rho_{UXC}
 =\sum_{u,x}p(u,x)\ketbra{u,x}_{UX}
 \otimes\rho_C^{u,x},
 \label{eq:s-lemma-input}
\end{equation}
where $X$ is binary, $U$ is a finite-valued classical register, and $C$ is an arbitrary finite-dimensional quantum reference register. Define the output states
\begin{equation}
 \begin{aligned}
 \rho^{\mathcal P}_{UQC}&=(\mathrm{id}_{UC}\otimes\mathcal P)(\rho_{UXC}),\\
 \rho^{\mathcal E}_{ULC}&=(\mathrm{id}_{UC}\otimes\mathcal E_\varepsilon)(\rho_{UXC}).
 \end{aligned}
 \label{eq:s-lemma-output}
\end{equation}
Then the conditional entropy inequality
\begin{equation}
 H(U\mid QC)_{\rho^{\mathcal P}}
 \leq H(U\mid LC)_{\rho^{\mathcal E}}
 \label{eq:s-lemma-entropy-comparison}
\end{equation}
holds for every input state of the form Eq.~\eqref{eq:s-lemma-input} if and only if
\begin{equation}
 \varepsilon\geq s^2.
 \label{eq:s-lemma-erasure-condition}
\end{equation}
\end{lemma}

Section~\ref{sec:s-erasure-proof} proves the lemma. Applying it one signal at a time gives the following corollary.

\begin{corollary}[Product-channel entropy comparison]
\label{cor:s-product-erasure-comparison}
Under Eq.~\eqref{eq:s-converse-condition}, for each accepted transcript $t$ of positive probability under the conditional law,
\begin{equation}
 H(K_A\mid E^n,T=t,W=w)
 \leq H(K_A\mid R,X_{\bar R},T=t,W=w).
 \label{eq:s-eve-erasure-entropy-bound}
\end{equation}
\end{corollary}

\begin{proof}
Fix $z$ and $t$ with $\Pr(Z^n=z,T=t\mid W=w)>0$. By Eqs.~\eqref{eq:s-converse-condition} and~\eqref{eq:s-erasure-probabilities}, we have
\begin{equation}
 s_0^2
 =\frac{(q_0-q_z)^2}{(q_0+q_z)^2}
 \leq\frac{q_x+q_y}{q_0+q_z}
 =\varepsilon_0,
 \qquad
 s_1^2\leq1=\varepsilon_1.
 \label{eq:s-overlap-erasure-condition}
\end{equation}
Thus Lemma~\ref{lem:s-erasure-comparison} applies to each position.

For $j=0,\ldots,n$, define the hybrid channel
\begin{equation}
 \mathcal N_j^{(z)}
 =\bigotimes_{i=1}^j\mathcal E_{\varepsilon_{z_i}}
 \otimes\bigotimes_{i=j+1}^n\mathcal P_{z_i},
 \label{eq:s-hybrid-channel}
\end{equation}
and the corresponding output state
\begin{equation}
 \sigma^{(j)}
 =(\mathrm{id}_{K_A}\otimes\mathcal N_j^{(z)})
 (\omega_{K_AX^n\mid z,t,w}).
\end{equation}
In particular, $\mathcal N_0^{(z)}=\mathcal P^{(z)}$ and $\mathcal N_n^{(z)}=\mathcal E^{(z)}$.

For each $j=1,\ldots,n$, the two channels $\mathcal N_{j-1}^{(z)}$ and $\mathcal N_j^{(z)}$ differ only at position $j$. Applying Lemma~\ref{lem:s-erasure-comparison} with
\begin{equation}
 U=K_A,\qquad X=X_j,\qquad
 C=L_1\cdots L_{j-1}Q_{j+1}\cdots Q_n
\end{equation}
gives
\begin{equation}
 \begin{aligned}
 &H(K_A\mid L_1\cdots L_{j-1}Q_j\cdots Q_n)_{\sigma^{(j-1)}}\\
 &\quad\leq
 H(K_A\mid L_1\cdots L_jQ_{j+1}\cdots Q_n)_{\sigma^{(j)}}.
 \end{aligned}
 \label{eq:s-hybrid-entropy-comparison}
\end{equation}
Since the outputs of all other positions are retained in the reference register $C$, no independence among the input bits is required.

Telescoping over all $n$ positions, and restoring the conditioning on $z$ and $t$, yields
\begin{equation}
 H(K_A\mid Q^n,Z^n=z,T=t,W=w)
 \leq H(K_A\mid L^n,Z^n=z,T=t,W=w).
\end{equation}
The erasure output string $L^n$ is in one-to-one correspondence with $(R,X_{\bar R})$. Hence
\begin{equation}
 H(K_A\mid Q^n,Z^n=z,T=t,W=w)
 \leq H(K_A\mid R,X_{\bar R},Z^n=z,T=t,W=w).
 \label{eq:s-product-entropy-comparison}
\end{equation}

Averaging over $Z^n$ according to Eq.~\eqref{eq:s-entropy-decomposition}, we obtain
\begin{equation}
 \begin{aligned}
 H(K_A\mid E^n,T=t,W=w)
 &\leq H(K_A\mid R,X_{\bar R},Z^n,T=t,W=w)\\
 &\leq H(K_A\mid R,X_{\bar R},T=t,W=w),
 \end{aligned}
\end{equation}
where the last inequality follows from the monotonicity of conditional entropy under discarding side information.
\end{proof}

\section{Public records and conditional independence}
\label{sec:s-condition-ind}

We use conditional independence to compare the erasure observer with Bob and show that, after any round with public transcript $t$, Bob's entropy advantage over Eve is at most $H(W\mid t)$.

\subsection{Conditional independence at a fixed transcript}

Fix $w$ with $\Pr(W=w)>0$. Since $W$ is independent of the source and the random tapes, fixing $W=w$ gives a classical protocol on the same source. In particular, Eq.~\eqref{eq:s-eve-erasure-entropy-bound} applies to this protocol:
\begin{equation}
 H(K_A\mid E^n,W=w,T=t)
 \le H(K_A\mid R,X_{\bar R},W=w,T=t)
\end{equation}
whenever $\Pr(T=t\mid W=w)>0$. We compare the right-hand side with the conditional entropy given Bob's records.

In this section, we write $X$ and $Y$ for the full strings $X^n$ and $Y^n$, respectively.

\begin{lemma}[Factorization for a fixed public record]
\label{lem:s-factorize}
For every fixed $w$, there are nonnegative local functions (depending on $w$) $f_{t,k},g_t$ such that
\begin{equation}
 \Pr(T=t,K_A=k \mid X=x,Y=y,W=w)=f_{t,k}(x)g_t(y).
 \label{eq:s-factorize}
\end{equation}
\end{lemma}

\begin{proof}
With $W=w$ fixed, for a public transcript $t$ with public seed $t_{\leq 0} = s_{\rm pub}$, at the $j$-round of public classical communication, the message that Alice or Bob will add to $t$ only depends on previous $t_{\leq (j-1)}$ and his/her private information. Let $a_t(x,s_A)$ be the indicator that Alice's announced messages match $t$ in all her rounds, given her private information $x,S_A$, and $b_t(y,s_B)$ similarly for Bob. Conditional on this public seed, the event that the final public transcript $T=t$ is equivalent to $a_t(x,s_A)b_t(y,s_B)=1$. The indicator of the event $K_A=k$ is $1_{\{\kappa_A(x,S_A,w,t)=k\}}$. Since $S_A$ and $S_B$ are independent, we obtain
  \begin{equation}
    \begin{aligned}
      \Pr(T=t,K_A=k \mid X=x,Y=y,W=w) &= \Pr(s_{\rm pub}) \mathbb{E}_{S_A,S_B}\qty[a_t(x,S_A)1_{\{\kappa_A(x,S_A,w,t)=k\}}b_t(y,S_B)]\\
      &= \Pr(s_{\rm pub}) \mathbb{E}_{S_A}\qty[a_t(x,S_A)1_{\{\kappa_A(x,S_A,w,t)=k\}}]\mathbb{E}_{S_B}\qty[b_t(y,S_B)]\\
      &= f_{t,k}(x)g_t(y),
    \end{aligned}
    \label{eq:localweights}
  \end{equation}
where
  \begin{equation}
    f_{t,k}(x) = \Pr(s_{\rm pub}) \mathbb{E}_{S_A}\qty[a_t(x,S_A)1_{\{\kappa_A(x,S_A,w,t)=k\}}], \qquad g_t(y)= \mathbb{E}_{S_B}\qty[b_t(y,S_B)].
  \end{equation}
Thus we can factorize $\Pr(T=t,K_A=k \mid X=x,Y=y,W=w)$ into two local functions.
\end{proof}

The above lemma further gives the following two corollaries.

\begin{corollary}\label{cor:s-condition-ind-1}
$K_A$ and $Y_R$ are conditionally independent given $R$, $X_{\bar R}$, $W$, and $T$.
\end{corollary}

\begin{proof}
If $q_x+q_y=0$, then $R=\varnothing$ almost surely by Eq.~\eqref{eq:s-erasure-probabilities}. In this case $Y_R$ is the empty string, so the claimed conditional independence holds trivially. Now suppose $q_x+q_y>0$. Fix $w,J,v,t$ such that $\Pr(W=w,R=J,X_{\bar J}=v,T=t)>0$. On this event, $Y_{\bar J}=v$ as well. By Bayes' rule,
  \begin{equation}
    \Pr(K_A=k, X_J = x_J, Y_J = y_J \mid R=J, X_{\bar J}=v, T=t,W=w) =\frac{\Pr(k,t \mid x_J, y_J, J, v,w) \Pr(x_J, y_J \mid J, v,w)}{\Pr(t \mid J, v,w)}.
  \end{equation}

Since we know $x,y$ once we know  $x_J, y_J, J, v$, and the choice of $R$ does not affect the protocol, by Lemma~\ref{lem:s-factorize} we have
  \begin{equation}
    \Pr(k,t \mid x_J, y_J, J, v,w) = \Pr(k, t \mid x, y,w) = f_{t,k}(x)g_t(y)
  \end{equation}

On the other hand, by the construction of the erasure channel Eq.~\eqref{eq:s-erasure-probabilities}, the bits $x_i, y_i$ at erased positions are independently uniform,
  \begin{equation}
    \Pr(X_i=x, Y_i=y \mid i \in R,w) = \frac{1}{4}, \qquad x,y \in \{0,1\}.
  \end{equation}

Since
  \begin{equation}
  \Pr(x_J,y_J\mid J,v,w)=4^{-\abs{J}}
  \end{equation}
is independent of the particular $x_J,y_J$, and $\Pr(t\mid J,v,W=w)$ is a fixed factor once $J,v,t,w$ are fixed, neither factor affects the normalization over $k,x_J,y_J$. Thus
  \begin{equation}
    \begin{aligned}
      \Pr(k, x_J, y_J \mid J, v, t,w) &\propto f_{t,k}(v,x_J) g_t(v,y_J), \\
      \Pr(k, x_J, y_J \mid J, v, t,w) &= \frac{f_{t,k}(v,x_J) g_t(v,y_J)}{[\sum_{k',x_J'} f_{t,k'}(v,x_J')] [\sum_{y_J'} g_{t}(v,y_J')]}.
    \end{aligned}
  \end{equation}

Summing over $x_J$ gives
  \begin{equation}
    \Pr(k, y_J \mid J, v, t,w) = \Pr(k \mid J,v,t,w) \Pr(y_J \mid J,v,t,w),
  \end{equation}
where
  \begin{equation}
    \Pr(k \mid J,v,t,w) = \frac{\sum_{x_J'} f_{t,k}(v,x_J')}{\sum_{k',x_J'} f_{t,k'}(v,x_J')}, \qquad \Pr(y_J \mid J,v,t,w) = \frac{g_{t}(v,y_J)}{\sum_{y_J'} g_{t}(v,y_J')},
  \end{equation}
which means $K_A$ and $Y_R$ are conditionally independent given $R$, $X_{\bar R}$, $W$, and $T$.
\end{proof}

\begin{corollary}\label{cor:s-condition-ind-2}
$K_A$ and $S_B$ are conditionally independent given $Y$, $W$, and $T$.
\end{corollary}

\begin{proof}
For an event $S_B\in\mathcal S$, define
  \begin{equation}
    g_{t,\mathcal S}(y)=\mathbb{E}_{S_B}\qty[b_t(y,S_B)1_{\{S_B\in\mathcal S\}}].
  \end{equation}

Then similar to Eq.~\eqref{eq:localweights} we have
  \begin{equation}
    \Pr(T=t,K_A=k, S_B\in\mathcal{S} \mid X=x,Y=y,W=w) = f_{t,k}(x)g_{t,\mathcal S}(y).
  \end{equation}

Then the conditional probability of $S_B \in \mathcal{S}$ is
  \begin{equation}
    \begin{aligned}
      &\Pr(S_B\in\mathcal{S} \mid K_A=k,Y=y,T=t,W=w) \\
      &\quad= \frac{\sum_x \Pr(x \mid y,w) \Pr(T=t,K_A=k, S_B\in\mathcal{S} \mid x,y,w)}{\sum_x \Pr(x \mid y,w) \Pr(T=t,K_A=k \mid x,y,w)} \\
      &\quad= \frac{\sum_x \Pr(x \mid y,w) f_{t,k}(x)g_{t,\mathcal S}(y)}{\sum_x \Pr(x \mid y,w) f_{t,k}(x)g_t(y)} \\
      &\quad= \frac{g_{t,\mathcal S}(y)}{g_t(y)},
    \end{aligned}
  \end{equation}
which is independent of $k$. So $K_A$ and $S_B$ are conditionally independent given $Y$, $W$, and $T$.
\end{proof}

\subsection{Bob's entropy advantage after public discussion}

Since $X_{\bar R} = Y_{\bar R}$ with probability one, Corollary~\ref{cor:s-condition-ind-1} gives
\begin{equation}\label{eq:s-condition-ind-1}
   H(K_A\mid R,Y,W=w,T=t) = H(K_A\mid R,X_{\bar R},Y_R,W=w,T=t) = H(K_A\mid R,X_{\bar R},W=w,T=t).
\end{equation}

On the other hand, by Corollary~\ref{cor:s-condition-ind-2} we have
\begin{equation}\label{eq:s-condition-ind-2}
   H(K_A\mid Y,W=w,T=t) = H(K_A\mid Y,S_B,W=w,T=t) = H(K_A \mid V_B,W=w,T=t).
\end{equation}

Combining these inequalities gives
\begin{equation}
 H(K_A\mid E^n,W=w,T=t)
 \le H(K_A\mid R,Y,W=w,T=t)
 \le H(K_A\mid V_B,W=w,T=t).
\end{equation}
Average over $w$ with weights $\Pr(W=w\mid T=t)$. Since $W$ is classical, $H(W\mid K_A,E^n,T=t)\ge0$. The chain rule therefore gives
\begin{equation}\label{eq:s-entropy-bound}
 \begin{aligned}
 H(K_A\mid E^n,T=t)
 &\le H(K_A,W\mid E^n,T=t)\\
 &\le H(W\mid T=t)+H(K_A\mid E^n,W,T=t)\\
 &\le H(W\mid T=t)+H(K_A\mid V_B,W,T=t).
 \end{aligned}
\end{equation}

In fact, the same bound holds at any round $j$ for any finite-valued candidate key $U_j$ that Alice can compute from her local information at that round. To see this, fix a public prefix $T_{\leq j}=t$ of positive probability and truncate the protocol at round $j$, accepting only on this prefix and taking $U_j$ as Alice's output. Applying Eq.~\eqref{eq:s-entropy-bound} to the truncated protocol gives the claimed bound with $K_A$ replaced by $U_j$ and $T=t$ by $T_{\leq j}=t$.

From now on, all entropies and states are evaluated in the normalized acceptance branch $\Omega_n$, and we write $H_\Omega(X\mid Y)$ for the corresponding conditional entropy. Since
\begin{equation}
 H_\Omega(K_A\mid E^n,T) = \sum_t \Pr(T=t\mid\Omega_n)H(K_A\mid E^n,T=t),
\end{equation}
and the analogous decomposition holds for the two terms on the right-hand side, averaging Eq.~\eqref{eq:s-entropy-bound} over the accepted law of $T$ gives
\begin{equation}\label{eq:s-entropy-bound-averaged}
 H_\Omega(K_A\mid E^n,T) \leq H_\Omega(W\mid T)+H_\Omega(K_A\mid V_B,W,T).
\end{equation}

\section{Correctness, secrecy, and the net key rate}
\label{sec:s-entropy-epsilon}

We combine Eq.~\eqref{eq:s-entropy-bound-averaged} with bounds in terms of the correctness and secrecy errors on acceptance to rule out a positive net key rate.

\subsection{Bounding the net key rate}

\begin{lemma}\label{lem:s-entropy-upper}
Define $h(x) = -x \log x - (1-x)\log(1-x)$ for $x \in [0,1]$, with logarithms to base~2. If the output key $K_A$ has length $\ell$, then
  \begin{equation}
     H_\Omega(K_A \mid V_B,W,T) \leq h(\epsilon_c) + \epsilon_c \ell.
  \end{equation}
\end{lemma}

\begin{proof}
For an $\ell$-bit output with $\ell\ge1$, Fano's inequality~\cite{CoverThomas2006} follows here by letting $L$ indicate a disagreement between the two keys, that is, $L = 1_{\{K_A \neq K_B\}}$. Since $K_B$ is a function of $(V_B,W,T)$ and $L$ is determined by $(K_A,K_B)$,
  \begin{equation}
    \begin{aligned}
      H_\Omega(K_A \mid V_B,W,T)&\leq H_\Omega(K_A \mid K_B)\\
      &=H_\Omega(L \mid K_B)+H_\Omega(K_A \mid L,K_B)\\
      &\leq H_\Omega(L) + \Pr(K_A \neq K_B \mid \Omega) H_\Omega(K_A \mid L=1,K_B) \\
      &\leq h(\epsilon_c)+\epsilon_c\log(2^\ell-1)
      \leq h(\epsilon_c)+\epsilon_c\ell.
    \end{aligned}
    \label{eq:s-fano}
  \end{equation}
When $L=0$, $K_B$ determines $K_A$. When $L=1$, at most $2^\ell-1$ values remain.
\end{proof}

\begin{lemma}\label{lem:s-entropy-lower}
Define $g(x) = (1+x)h(x/(1+x))$, and let $\ell$ be the length of the output key string $K_A$, then
  \begin{equation}
     H_\Omega(K_A \mid E^n,T) \geq (1-\epsilon_s) \ell - g(\epsilon_s).
  \end{equation}
\end{lemma}

\begin{proof}
For states $\rho_{AB},\sigma_{AB}$ that are both classical on the same register $A$, Winter's bound~\cite[Lemma~2]{Winter2016} states
  \begin{equation}
  \frac{1}{2}\norm{\rho-\sigma}_1\leq\epsilon
  \quad\Longrightarrow\quad
  \abs{H(A \mid B)_\rho-H(A \mid B)_\sigma}\le\epsilon\log d_A+g(\epsilon).
  \label{eq:s-winter}
  \end{equation}

Take $A=K_A$, $B=E^nT$, and compare the accepted state $\rho = \rho_{K_A E^n T \mid \Omega_n}$ to a uniform key independent of $E^nT$
  \begin{equation}
    \sigma = \tau_\ell \otimes \rho_{E^nT \mid \Omega_n}, \qquad \tau_\ell = \frac{1}{2^\ell} I_{2^\ell}.
  \end{equation}
The ideal conditional entropy is $\ell$, giving
  \begin{equation}
    \begin{aligned}
      \abs{H_\Omega(K_A \mid E^n,T) - \ell} &\leq \epsilon_s \ell + g(\epsilon_s), \\
      H_\Omega(K_A \mid E^n,T) &\geq (1-\epsilon_s)\ell-g(\epsilon_s).
    \end{aligned}
  \label{eq:s-secret}
  \end{equation}
\end{proof}

\begin{proof}[Proof of Lemma~\ref{lem:s-classical-weakened}]
Combining Lemmas~\ref{lem:s-entropy-upper} and~\ref{lem:s-entropy-lower} with Eq.~\eqref{eq:s-entropy-bound-averaged} gives
\begin{equation}
\label{eq:s-accepted-key-bounds}
\begin{aligned}
  (1-\epsilon_s)\ell-g(\epsilon_s)
  &\leq H_\Omega(K_A\mid E^n,T)\\
  &\leq H_\Omega(K_A\mid V_B,W,T)+H_\Omega(W\mid T)\\
  &\leq h(\epsilon_c)+\epsilon_c\ell+H_\Omega(W\mid T).
\end{aligned}
\end{equation}

Let $m_n=H(W)$ be the entropy of the preshared randomness before the protocol. Since the public transcript determines acceptance,
\begin{equation}
\label{eq:s-accepted-seed-entropy}
\begin{aligned}
  p_{\rm acc}^{(n)}H_\Omega(W\mid T)
  &=\sum_{t:\,t\text{ accepted}}\Pr(T=t)H(W\mid T=t)\\
  &\leq H(W\mid T)\leq H(W)=m_n.
\end{aligned}
\end{equation}
Write $p=p_{\rm acc}^{(n)}$ and $\delta_n=\epsilon_c^{(n)}+\epsilon_s^{(n)}$. Multiplying Eq.~\eqref{eq:s-accepted-key-bounds} by $p$ and applying Eq.~\eqref{eq:s-accepted-seed-entropy} gives
\begin{equation}
 \begin{aligned}
 p(1-\delta_n)(\ell_n-m_n)
 &\le m_n(1-p+p\delta_n)+p\bigl[h(\epsilon_c^{(n)})+g(\epsilon_s^{(n)})\bigr]\\
 &\le m_n(1-p+\delta_n)+h(\epsilon_c^{(n)})+g(\epsilon_s^{(n)}).
 \end{aligned}
 \label{eq:s-key-rate-explicit}
\end{equation}
The rate condition in Sec.~\ref{sec:s-model} gives $m_n(1-p+\delta_n)=o(n)$. Both error terms $h(\epsilon_c^{(n)})$ and $g(\epsilon_s^{(n)})$ vanish, and $p(1-\delta_n)\to1$. Dividing by $np(1-\delta_n)$ therefore gives $\limsup_{n\to\infty}(\ell_n-m_n)/n\le0$. A constant seed and an empty output attain rate zero, proving the converse.
\end{proof}

If the parties use at most $C$ bits of preshared entropy per input pair, the seed contribution on the right of Eq.~\eqref{eq:s-key-rate-explicit}, divided by $n$, is at most $C(1-p+\delta_n)$. It therefore vanishes however slowly the abort probability and the two conditional errors tend to zero. The condition also permits superlinear seed entropy. For example, if the abort probability and both errors decay exponentially in $n$, the seed entropy may grow as any fixed polynomial in $n$.

\subsection{A counterexample using only preshared randomness}
\label{sec:s-seed-counterexample}

Fix any $m_n$ with $m_n/n\to\infty$ and set $\ell_n=\lceil m_n+n\rceil$. Alice and Bob ignore the quantum source, always accept, and output the same preshared string $W$ without public communication. The string is independent of the source and Eve. With probability $a_n$ it is set to $0^{\ell_n}$, and otherwise it is drawn uniformly from $\{0,1\}^{\ell_n}$. Its entropy varies continuously from $\ell_n$ to zero as $a_n$ varies from zero to one, so we can choose $a_n$ such that $H(W)=m_n$.

Let $B$ record the choice between these two branches. Then
\begin{equation*}
 (1-a_n)\ell_n=H(W\mid B)\le m_n\le H(W,B)
 =(1-a_n)\ell_n+h(a_n).
\end{equation*}
Since $h(a_n)\le1$, we have $a_n\ell_n=\ell_n-m_n+O(1)=n+O(1)$, so $a_n\to0$. The correctness error is zero. The secrecy error is the total variation distance from the uniform distribution, $\epsilon_s^{(n)}=a_n(1-2^{-\ell_n})\to0$. The apparent net rate and the error contribution to the rate condition satisfy
\begin{equation*}
 \frac{\ell_n-m_n}{n}\longrightarrow1,
 \qquad
 \frac{m_n\epsilon_s^{(n)}}{n}
 =\frac{m_n}{\ell_n}\,\frac{a_n\ell_n}{n}\,(1-2^{-\ell_n})\longrightarrow1.
\end{equation*}
Thus the string's nominal length exceeds its entropy by about one bit per input pair, although the parties have used no quantum data. The second limit shows exactly why this protocol violates the rate condition in Sec.~\ref{sec:s-model}.

\section{Proof of the erasure comparison lemma}
\label{sec:s-erasure-proof}

We prove Lemma~\ref{lem:s-erasure-comparison} by showing that the entropy comparison holds for every input and quantum reference system exactly when the erasure probability is at least the squared overlap of the two pure outputs.

\subsection{Quadratic comparison at the critical erasure probability}
Let us first consider the critical erasure probability $\varepsilon=s^2$. For $0<s<1$, choose vectors
\begin{equation}
 \ket{\psi_0}=\ket{0},\qquad \ket{\psi_1}=s\ket{0}+\eta\ket{1},\qquad
 \eta=\sqrt{1-s^2}.
\end{equation}
We take $\mathcal H_Q=\operatorname{span}\{\ket{\psi_0},\ket{\psi_1}\}$ throughout this proof, so the regularized output on $QC$ is positive definite on $\mathcal H_Q\otimes\mathcal H_C$. As the input is classical on $X$, its positive blocks obey
\begin{equation}
 \sigma_{XC}=\sigma_0\oplus\sigma_1,\qquad
 \sigma_x=p(x)\rho_C^x,\qquad \Tr(\sigma_0+\sigma_1)=1.
\end{equation}

Defining
\begin{equation}
 \mathcal M=\mathcal P_s\otimes\operatorname{id}_C,\qquad
 \mathcal N=\mathcal E_{s^2}\otimes\operatorname{id}_C,
\end{equation}
the two output states are
\begin{equation}
 \mathcal M(\sigma)=\sum_x\ketbra{\psi_x}\otimes\sigma_x,\qquad
 \mathcal N(\sigma)=\eta^2\sigma_0\oplus\eta^2\sigma_1\oplus s^2(\sigma_0+\sigma_1).
 \label{eq:s-maps}
\end{equation}

The blocks of $\mathcal N(\sigma)$ are ordered $0,1,?$. Its erasure block contains $\sigma_0+\sigma_1$ because either input can yield $?$ with the same probability.

Generally speaking, by defining the symmetric-logarithmic-derivative (SLD) quadratic form
\begin{equation}
 J_\tau(D)=\sup_{L=L^\dagger}\{2\Tr(DL)-\Tr(\tau L^2)\},
 \label{eq:s-sld-definition}
\end{equation}
including an optimization over all Hermitian tests, one can derive
\begin{equation}
 J_{\mathcal M(\sigma)}(\mathcal M(D))\ge
 J_{\mathcal N(\sigma)}(\mathcal N(D)).
 \label{eq:s-sld-order}
\end{equation}

This can further show
\begin{equation}
 D(\mathcal M(\rho)\|\mathcal M(\sigma))\ge
 D(\mathcal N(\rho)\|\mathcal N(\sigma)),
 \label{eq:s-relative-order}
\end{equation}
where
\begin{equation}
 D(\rho\|\sigma)=\Tr[\rho(\log_2\rho-\log_2\sigma)]
\end{equation}
is the quantum relative entropy. Finally, the above relation implies Eq.~\eqref{eq:s-lemma-entropy-comparison}. We now provide the details of the proof.

\paragraph{Channel maps and a moment-preserving lift.} First let's explore the properties that any Hermitian test $L$ preserve to obtain Eq.~\eqref{eq:s-sld-order}. Write $P_x=\ketbra{\psi_x}$, for a block-diagonal Hermitian test with blocks $L_0,L_1,L_?$ on the erasure output, define the lifted test
\begin{equation}
 \widehat L= (I-P_1)\otimes L_0+(I-P_0)\otimes L_1+(P_0+P_1-I)\otimes L_?.
 \label{eq:lift}
\end{equation}

The SLD construction \eqref{eq:s-sld-definition} needs a Hermitian observable and its square. For any block-diagonal Hermitian $L$, the lifted $\widehat L$ matches both moments for each $x$,
\begin{equation}
 \expval{\widehat L}{\psi_x}=\eta^2L_x+s^2L_?,\qquad
 \expval{\widehat L^2}{\psi_x}=\eta^2L_x^2+s^2L_?^2.
 \label{eq:moments}
\end{equation}

To see this, write the vector orthogonal to $\ket{\psi_1}$ as
\begin{equation}
 \ket{\psi_1^\perp}=\eta\ket{0}-s\ket{1}, \qquad \ket{\psi_0} = s\ket{\psi_1}+\eta\ket{\psi_1^\perp}.
\end{equation}
For any $v\in\mathcal H_C$, Eq.~\eqref{eq:lift} gives
\begin{equation}
 \begin{aligned}
  \widehat L(\ket{\psi_0}\otimes v)
  &=\eta\ket{\psi_1^\perp}\otimes L_0v+s\ket{\psi_1}\otimes L_?v,\\
  \widehat L(\ket{\psi_1}\otimes v)
  &=\eta\ket{1}\otimes L_1v+s\ket{0}\otimes L_?v.
 \end{aligned}
 \label{eq:s-action}
\end{equation}
Inner products with the input vectors give the first identity in Eq.~\eqref{eq:moments}. Squared norms give the second since the two output vectors on the first system are orthogonal in each line. For a Hermitian perturbation $D=D_0\oplus D_1$, taking the trace yields
\begin{equation}
 \Tr[\mathcal M(D)\widehat L]=\Tr[\mathcal N(D)L],\qquad
 \Tr[\mathcal M(\sigma)\widehat L^2]=\Tr[\mathcal N(\sigma)L^2].
 \label{eq:testvalues}
\end{equation}

\paragraph{Optimization over Hermitian tests.}

We now use the matched moments to compare the optimal quadratic test values for the two channels, retaining the reference system in both cases. For a positive definite $\tau$ and a Hermitian perturbation $D$, stationarity of SLD \eqref{eq:s-sld-definition} requires
\begin{equation}
 \tau L+L\tau=2D.
\end{equation}
In an eigenbasis of $\tau$ with eigenvalues $\lambda_i$, this gives
\begin{equation}
 L_{ij}=\frac{2D_{ij}}{\lambda_i+\lambda_j},\qquad
 J_\tau(D)=\sum_{i,j}\frac{2\abs{D_{ij}}^2}{\lambda_i+\lambda_j}.
 \label{eq:s-sld}
\end{equation}
For a block-diagonal output with blocks $\tau_j$ and perturbation with blocks $D_j$, the blocks $L_{jk}$ of a general Hermitian test obey
\begin{equation}
 \Tr(\tau L^2)=\sum_j\Tr(\tau_jL_{jj}^2)
 +\sum_{j\ne k}\Tr(\tau_jL_{jk}L_{jk}^\dagger),\qquad
 \Tr(DL)=\sum_j\Tr(D_jL_{jj}).
 \label{eq:s-offdiag}
\end{equation}
The second sum in $\Tr(\tau L^2)$ is nonnegative, so off-diagonal label blocks cannot improve the objective. Define the objective for a channel $\mathcal T$ by
\begin{equation}
  Q_{\mathcal T}(A)=2\Tr[\mathcal T(D)A]-\Tr[\mathcal T(\sigma)A^2].
\end{equation}
For $\mathcal T=\mathcal M,\mathcal N$, Eq.~\eqref{eq:testvalues} gives
\begin{equation}
 \begin{aligned}
 \sup_{A=A^\dagger}Q_{\mathcal M}(A)
 &\ge\sup_{L=L_0\oplus L_1\oplus L_?}Q_{\mathcal M}(\widehat L)\\
 &=\sup_{L=L_0\oplus L_1\oplus L_?}Q_{\mathcal N}(L)
 =\sup_{L=L^\dagger}Q_{\mathcal N}(L).
 \end{aligned}
 \label{eq:s-suprema}
\end{equation}
Restricting arbitrary tests to lifts gives the inequality. Equations~\eqref{eq:testvalues} and~\eqref{eq:s-offdiag} give the two equalities. Thus, for every reference,
\begin{equation}
 J_{\mathcal M(\sigma)}(\mathcal M(D))\ge
 J_{\mathcal N(\sigma)}(\mathcal N(D)).
 \label{eq:sldorder}
\end{equation}

\subsection{From the quadratic form to conditional entropy}

To pass from SLD to relative entropy, we express the curvature of the negative von Neumann entropy as an average of $J$. Using natural logarithms here, define
\begin{equation}
 F(\tau)=\Tr(\tau\ln\tau).
\end{equation}
Using the identity
\begin{equation}
  \ln \tau = \int_0^\infty \qty[\frac{I}{1+r}-(\tau+rI)^{-1}] \dd r,
\end{equation}
the second-order derivative of $F$ in direction $D$ is
\begin{equation}
 \begin{aligned}
 G_\tau(D)
 &=\int_0^\infty\Tr\qty[D(\tau+rI)^{-1}D(\tau+rI)^{-1}]\dd r\\
 &=\sum_{i,j}\abs{D_{ij}}^2
 \frac{\ln\lambda_i-\ln\lambda_j}{\lambda_i-\lambda_j}.
 \end{aligned}
 \label{eq:s-bkm}
\end{equation}
For equal eigenvalues the quotient has limit $1/\lambda_i$. This is the Bogoliubov--Kubo--Mori quadratic form.

The weights of $\abs{D_{ij}}^2$ differ in Eqs.~\eqref{eq:s-sld} and~\eqref{eq:s-bkm}. To recover the logarithmic weight by integration, append a reference qubit and set, for $0<t<1$,
\begin{equation}
 \widehat\tau_t=\begin{pmatrix}t\tau&0\\0&(1-t)\tau\end{pmatrix},\qquad
 \widehat D=\begin{pmatrix}0&D\\D&0\end{pmatrix}.
 \label{eq:s-qubit}
\end{equation}
Substitution into Eq.~\eqref{eq:s-sld} and Hermiticity of $D$ give
\begin{equation}
 J_{\widehat\tau_t}(\widehat D)
 =4\sum_{i,j}\frac{\abs{D_{ij}}^2}{t\lambda_i+(1-t)\lambda_j}.
 \label{eq:s-qubitvalue}
\end{equation}
Since
\begin{equation}
 \int_0^1\frac{\dd t}{t\lambda_i+(1-t)\lambda_j}
 =\frac{\ln\lambda_i-\ln\lambda_j}{\lambda_i-\lambda_j},
 \label{eq:s-scalar}
\end{equation}
integration gives the following identity~\cite[Sec.~3.2]{Hirche2026}
\begin{equation}
 G_\tau(D)=\frac14\int_0^1 J_{\widehat\tau_t}(\widehat D) \dd t.
 \label{eq:bridge}
\end{equation}

Enlarging $\sigma_x, D_x$ in the same way as Eq.~\eqref{eq:s-qubit} and applying integration thus gives
\begin{equation}
 G_{\mathcal M(\sigma)}(\mathcal M(D))
 \ge G_{\mathcal N(\sigma)}(\mathcal N(D)).
 \label{eq:s-gorder}
\end{equation}

For normalized positive definite $\rho,\sigma$, put $D=\rho-\sigma$ and $\tau_t=\sigma+tD$. With $D(\rho\|\sigma) \equiv \Tr(\rho (\log \rho - \log \sigma))$ being the quantum relative entropy, Taylor's integral remainder gives
\begin{equation}
 \begin{aligned}
 D(\rho\|\sigma)
 &= \frac{1}{\ln2} \qty(F(\rho)-F(\sigma)-\Tr[D(\ln\sigma+I)])\\
 &= \frac{1}{\ln2} \qty(\int_0^1(1-t)G_{\tau_t}(D)\dd t).
 \end{aligned}
 \label{eq:s-relintegral}
\end{equation}
The first equality uses $\Tr D=0$. Applying Eq.~\eqref{eq:s-gorder} along the segment joining the two inputs gives
\begin{equation}
 D(\mathcal M(\rho)\|\mathcal M(\sigma))\ge
 D(\mathcal N(\rho)\|\mathcal N(\sigma)).
 \label{eq:relativeorder}
\end{equation}

For either channel $\mathcal T$, define the average input, the conditional output and the joint state by
\begin{equation}
 \bar\rho=\sum_u p(u)\rho^u,\qquad
 \tau_u=\mathcal T(\rho^u),\qquad
 \zeta_{UO}=\sum_u p(u)\ketbra{u}\otimes\tau_u.
\end{equation}
The orthogonal $u$ blocks give the first line below. Expanding the relative entropy with respect to the average output $\zeta_O=\mathcal T(\bar\rho)$ and substituting the block entropy gives
\begin{equation}
 \begin{aligned}
 S(\zeta_{UO})&=H(U)+\sum_u p(u)S(\tau_u),\\
 \sum_u p(u)D(\tau_u\|\zeta_O) &= \sum_u p(u) \Tr(\tau_u \log \tau_u) - \sum_u p(u) \Tr(\tau_u \log \zeta_O) \\
 &=-\sum_u p(u)S(\tau_u) + S(\zeta_O)\\
 &=S(\zeta_U)+S(\zeta_O)-S(\zeta_{UO})= I(U:O)_\zeta.
 \end{aligned}
 \label{eq:s-holevo}
\end{equation}
Averaging Eq.~\eqref{eq:relativeorder} over the ensemble proves $I(U:QC)_{\rho^{\mathcal P}} \geq I(U:LC)_{\rho^{\mathcal E}}$. Equivalently,
\begin{equation}\label{eq:s-thms2-restated}
   H(U\mid QC)_{\rho^{\mathcal P}} \leq H(U\mid LC)_{\rho^{\mathcal E}}.
\end{equation}

To remove invertibility assumptions, let $d_C$ be the dimension of the reference and replace every ensemble member $\rho^u$ by
\begin{equation}
 (1-\delta)\rho^u+\delta\qty(\frac{I_X}{2}\otimes\frac{I_C}{d_C}),
 \qquad 0<\delta<1.
\end{equation}
For $0<s<1$ both outputs are then positive definite on their output spaces. Taking $\delta\to0^+$ by finite-dimensional entropy continuity extends the result to zero input probabilities and singular reference states.

\subsection{The exact erasure threshold}

It remains to consider the general case when $\varepsilon \neq s^2$. If $\varepsilon>s^2$, construct an intermediate erasure channel $\mathcal{E}'=\mathcal{E}_{s^2}$ with erasure probability $s^2$. For those symbols that are still visible, choose the extra erasure probability $r$ to give total erasure probability $\varepsilon$,
\begin{equation}
 r=\frac{\varepsilon-s^2}{1-s^2},\qquad s^2+(1-s^2)r=\varepsilon.
\end{equation}
Data processing thus gives
\begin{equation}
  I(U:QC)_{\rho^{\mathcal P}} \geq I(U:LC)_{\rho^{\mathcal E'}} \geq I(U:LC)_{\rho^{\mathcal E_\varepsilon}}.
\end{equation}
So Eq.~\eqref{eq:s-thms2-restated} holds for every $\varepsilon > s^2$.

If $\varepsilon < s^2$, we provide a counterexample. Take a trivial reference $C$, $U=X$, and let $p$ be the probability of input one. The conditional quantum outputs are pure, whereas the erasure output identifies the input with probability $1-\varepsilon$. Thus
\begin{equation}
 I(X:L)=(1-\varepsilon)h(p),\qquad I(X:Q)=S(\bar\rho_Q(p)) = h(\lambda_-(p)),\qquad \bar\rho_Q(p)=(1-p)\ketbra{\psi_0} +p\ketbra{\psi_1},
\end{equation}
where $\lambda_-(p)$ is the smaller eigenvalue of $\bar\rho_Q(p)$ and is given by
\begin{equation}
 \lambda_-(p)=\frac{1-\sqrt{1-4p(1-p)(1-s^2)}}2=(1-s^2)p+O(p^2).
 \label{eq:s-biased-eigenvalue}
\end{equation}

Using
\begin{equation}
  h(x)=x\log(1/x)+O(x),\qquad x \to 0^+,
\end{equation}
the normalized information difference therefore satisfies
\begin{equation}
 \lim_{p \to 0^+}\frac{I(X:Q)-I(X:L)}{h(p)}=\varepsilon-s^2<0.
 \label{eq:s-biased-limit}
\end{equation}
So this example violates Eq.~\eqref{eq:s-thms2-restated} when $p$ is sufficiently small.

The preceding argument establishes the comparison for $0<s<1$. It remains to treat the two endpoints. At $s=0$ the orthogonal quantum outputs reveal $X$, so every erasure channel is a postprocessing of this output with $C$ retained. At $s=1$ the pure states coincide, so $Q$ adds no information about $U$ to that available in $C$. The erasure channel gives equality for all inputs at $\varepsilon=1$. For $\varepsilon<1$, a uniform $U=X$ and a trivial reference give $1-\varepsilon$ bits of mutual information with $L$.

In conclusion, Eq.~\eqref{eq:s-thms2-restated} holds iff $\varepsilon \geq s^2$, proving Lemma~\ref{lem:s-erasure-comparison}.

\end{document}